\documentclass[aps,
    pra,10pt,
    a4paper,
    showpacs,
    twocolumn,
    superscriptaddress,
    nofootinbib
]{revtex4-2}

\usepackage{amsmath,amssymb,mathtools} \usepackage{bm}
\usepackage{braket}
\usepackage{cancel}

\usepackage[T2A]{fontenc}
\usepackage[utf8]{inputenc}
\usepackage[dvipsnames]{xcolor} \usepackage{graphicx}
\usepackage{dcolumn}
\usepackage{multirow}
\usepackage[normalem]{ulem}
\usepackage{verbatim}
\usepackage[caption=false]{subfig}

\usepackage[hypertexnames=false]{hyperref}
\hypersetup{colorlinks=true,linkcolor=blue,citecolor=blue,urlcolor=blue}

\def\be{\begin{equation}}
\def\ee{\end{equation}}
\def\bea#1\eea{\begin{align}#1\end{align}}
\def\BEA{\begin{eqnarray}}
\def\EEA{\end{eqnarray}}
\def\BC{\begin{cases}}
\def\EC{\end{cases}}

\newcommand{\aleq}[1]{\begin{equation}
    \begin{aligned}
    #1
    \end{aligned}
\end{equation}}

\begin{document}

\title{Dephasing-dominated backscattering in a helical edge state coupled to a diffusive island }

\author{R.A. Niyazov}
\affiliation{Ioffe Institute, St. Petersburg 194021, Russia}
\affiliation{NRC ``Kurchatov Institute'', Petersburg Nuclear Physics Institute, Gatchina 188300, Russia}

\author{I.V. Krainov}
\affiliation{Ioffe Institute, St. Petersburg 194021, Russia}

\author{D.N. Aristov}
\affiliation{Ioffe Institute, St. Petersburg 194021, Russia}
\affiliation{NRC ``Kurchatov Institute'', Petersburg Nuclear Physics Institute, Gatchina 188300, Russia}
\affiliation{Department of Physics, St. Petersburg State University, St. Petersburg 199034, Russia}

\author{V.Y. Kachorovskii}
\affiliation{Ioffe Institute, St. Petersburg 194021, Russia}

\date{\today}

\begin{abstract}
We study interaction-induced backscattering in a two-dimensional
  topological insulator whose helical edge states are tunnel-coupled to a
  nearby diffusive puddle of size $L$ and diffusion coefficient $D$. In the absence of
  electron--electron interactions, time-reversal symmetry enforces exact
  cancellation between the diffuson and cooperon contributions. Interactions
  induce dephasing at a rate $\Gamma_\varphi$, suppressing the cooperon and
  yielding a finite backscattering probability $W_{\rm bs}$. We calculate
  $W_{\rm bs}$ for two models, with spin-orbit coupling either in the island
  or at the tunneling contact. The result depends on the relative magnitudes
  of the Thouless rate $D/L^2$, the dephasing rate $\Gamma_\varphi$, and the
  escape rate. At very small $D/L^2$, the backscattering conductance varies
  slowly, with a logarithmic temperature dependence. In the opposite limit of very
  large $D/L^2$, the homogeneous-mode approximation ($\mathbf q=0$) gives
  a temperature-independent backscattering probability when dephasing is
  sufficiently fast. This probability depends strongly on the spin-orbit
  (SO) splitting $\Delta_{\rm SO}$. In the weak-SO limit, it scales as
  $\Delta_{\rm SO}^6 \tau$ and therefore decreases with decreasing momentum
  relaxation time. Hence, counterintuitively, disorder enhances topological protection in this regime  by slowing spin relaxation.

\end{abstract}

\maketitle

\section{Introduction} \label{Introduction}

Two-dimensional (2D) topological insulators (TIs) --- materials insulating in the bulk but having conducting helical edge states (HES)   on the boundary --- were predicted theoretically \cite{Bernevig_2006_1, Bernevig_2006_2, Kane_2005} and realized experimentally \cite{Molenkamp_2007} more than fifteen years ago.   The key property of the HES is spin-momentum locking, i.e., inversion of the spin direction with inversion of the electron  momentum.  
This implies that HES form ideal ballistic conductors with topological protection against backscattering by non-magnetic disorder. However,  experimentally this protection is effective only for short  samples with an HES length not exceeding a few microns  (see Refs.~\cite{Molenkamp_2013, Kvon_2019, Kvon_2023} and references therein). For relatively long samples ($\geq 3 \mu$m for an HgTe-based quantum well   \cite{Kvon_2023}), this protection is ineffective even in the absence of magnetic impurities and an external magnetic field.
Importantly, the experimentally  observed resistivity in this case is temperature-independent in a sufficiently wide range of temperatures  (see the inset in  Fig. 1a  of \cite{Kvon_2023}, where resistivity is independent of $T$ within the interval 1 K $<T <$10 K). 

Backscattering  becomes possible in  interacting systems:
a mechanism  assuming  electron-electron  scattering in  HES in combination with conventional  scattering  was suggested  in Ref.~\cite{Glazman_2012} as well as a mechanism  involving interaction-mediated spin-flip   scattering in a charge puddle tunnel-coupled to  HES  \cite{Glazman_2013_2, Glazman_2014} or in  a short-range conventional (non-magnetic) scatterer \cite{Sablikov_2020}.     Both mechanisms might, in principle, explain the observed violation  of the topological protection. However,   both scenarios predict a strong increase in  the backscattering  conductance with temperature $T$. 
Such   strong temperature dependence of backscattering conductance is poorly supported by experimental data showing a more or less constant backscattering rate within a wide temperature interval  \cite{Kvon_2023}.
To be more precise,   Ref.~\cite{Glazman_2014} predicts saturation of the backscattering probability $W_{\rm bs}$ at a $T-$independent level, ${W_{\rm bs} \sim \hbar\Gamma_{\rm out}/\Delta_{\rm 2D}}$   for a sufficiently high electron-electron collision  rate, specifically for 
\be 
\Gamma_{\rm ee} 
\gg  {\Gamma_{\rm out}} .
\label{eq:Glazman-condition}
\ee 
Here, $\Gamma_{\rm ee}  $ is the electron-electron collision rate,    $\Gamma_{\rm out}$ is the frequency of escape from the charged puddle to the edge and $\Delta_{\rm 2D}$ is the level spacing in the island.

In this work, we show that the backscattering probability saturates under the condition  
\be \Gamma_{\varphi} 
\gg  {\Gamma_{\rm out}},
\label{eq:our-ineq}
\ee which may be a substantially weaker condition than Eq.~\eqref{eq:Glazman-condition}. Indeed, in the experimentally relevant temperature range, there are reasons to expect that $\Gamma_{\varphi} \gg \Gamma_{\rm ee}.$ 
First, given that the mobilities reported in Ref.~\cite{Kvon_2023} correspond to $\hbar /\tau \approx 30-40$ K, we conclude that temperatures $ \lesssim  10$ K correspond to the condition $T \ll \hbar/\tau .$ On the other hand, the Thouless energy $E_{\rm Th}=\hbar D/L^2 $ of a charged island of micron-scale size $L$ (here $D$ is the diffusion coefficient) is on the order of a few kelvins. For $E_{\rm Th} \ll  T \ll \hbar/\tau,$ $\Gamma_{\varphi}$ exceeds the inelastic scattering rate $\Gamma_{\rm ee}$ by a large logarithmic factor, which changes with increasing $T$ from $\ln (T/E_{\rm Th}) $ to $\ln(g),$ where $g=k_{\rm F } l/2 $ is the dimensionless conductance of the island per spin component, $g\gg 1,$ 
and $l=v_{\rm 2D} \tau$ \cite{Altshuler1982,Narozhny2002}.

 Another source of rapid dephasing is the openness of the system, which allows states in the island to decay. This decay can give rise to a dephasing rate substantially larger than the escape rate $\Gamma_{\rm out}.$ In particular, Ref.~\cite{Dmitriev_2010} showed that for a one-dimensional ring with level spacing $\Delta_{\rm 1D}$, at relatively high temperatures $T \gg \Delta_{\rm 1D}$, telegraph noise from interacting electrons tunneling within a thermal window of width $T$ around the Fermi level causes dephasing with $\Gamma_\varphi=\Gamma_{\rm out} T/\Delta_{\rm 1D} \gg \Gamma_{\rm out}.$ We recently showed~\cite{Krainov_2025} that such dephasing can be important for scattering in the edge state of a topological insulator. For an artificial chiral island tunnel-coupled to the edge states, it leads to effective backscattering. 
Specifically,  we  discussed an interaction-induced backscattering mechanism \cite{Krainov_2025}, which  does not need direct   inelastic scattering  and involves interaction effects  only through dephasing. 
The mechanism is caused by    the so-called zero-mode fluctuations in a  puddle which lead to  dephasing by telegraph noise of tunneling electrons with the rate  $\Gamma_\varphi=\Gamma_{\rm out} T/\Delta_{\rm 1D} \gg \Gamma_{\rm out}.$
We   predicted a temperature-independent  backscattering rate in a wide temperature range. The results of    
Ref.~\cite{Krainov_2025}, which were limited to a simplified, not very realistic model  of the puddle (an artificial cavity in the bulk of a TI located near the edge channel), were generalized to the case of a realistic {\it ballistic} charged island in Ref.~\cite{Krainov_2026}.   The mechanism due to zero-mode fluctuations, with its linear temperature dependence, may also be relevant for a {\it diffusive} island, $l \ll L,$ especially at low temperatures, $T\ll E_{\rm Th}, $ where the dephasing rate in a closed system is strongly suppressed~\cite{Blanter1996,Treiber2011,Kozii2016}: $\Gamma_\varphi \sim \Gamma_{\rm ee} \propto  T^2/g E_{\rm Th}.$  

A detailed calculation of dephasing induced by zero-mode fluctuations in a {\it diffusive} island will be presented elsewhere. In this paper, we discuss the coupling of the helical edge states to such a diffusive island, treating dephasing phenomenologically by introducing a dephasing rate into the interference contributions and assuming that $\Gamma_\varphi \gg  \Gamma_{\rm ee}.$    The suggested mechanism implies the existence of the spin-orbit (SO) interaction  in the puddle, with  the corresponding SO band splitting $\Delta_{\rm SO}=\hbar \alpha_{\rm SO} v_{\rm F},  $ which can be quite large in topological insulators.

Specifically, we consider a diffusive island, which can appear  due to  a long-range potential fluctuation, tunnel-coupled to the HES (see Fig.~\ref{fig:island1}). We take into account the phenomenological dephasing rate $\Gamma_\varphi =1/\tau_\varphi $ and take into account--in addition to the escape rate $\Gamma_{\rm out}$ from the tunneling contact--non-zero bulk decay from the island with the rate  $\Gamma_0,$ which can appear due to tunneling into other islands or into the substrate.  Although the rate $\Gamma_{\rm out}$ is much smaller than the rate $\Gamma_{\rm Th}=E_{\rm Th}/\hbar $, we assume that the bulk escape rate $\Gamma_0$ from the island can be sufficiently large and consider below both the $\Gamma \ll \Gamma_{\rm Th}$ and $\Gamma \gg \Gamma_{\rm Th}$ regimes, where $\Gamma = \Gamma_{\rm out} + \Gamma_0$ is the total escape rate from the island.

We demonstrate that in the presence of the spin-orbit interaction   there are  diffusive trajectories having a non-zero backscattering amplitude $A_n$ ($n$ indexes different diffusive trajectories). However, in the absence of  interaction, the contribution  of any trajectory is exactly compensated---due to time-reversal symmetry---by the contribution of the time-reversed trajectory  having amplitude $A_n^\prime = -A_n,$ and, consequently, the backscattering probability is exactly zero, $ W_{\rm bs} \propto  \sum_n|A_n+A_n^\prime|^2\equiv 0. $  Interaction leads to dephasing, so that exact compensation fails:  $$ W_{\rm bs} = D + C  \neq 0. $$ Here,  $D  \propto \sum_n \left( |A_n|^2+ |A_n^\prime|^2\right)$  and  $C  \propto 2 {\rm Re}  \sum_n A_n^* A_n^\prime$  represent, respectively, classical and  interference    diffusive contributions (the so-called  diffuson and cooperon). Interaction-induced dephasing   suppresses the cooperon while leaving the diffuson intact.    This conclusion is consistent with the numerical calculations of Ref.~\cite{Essert2015}.

Below, we calculate  the corresponding backscattering probability, $ W_{\rm bs},$ and discuss  its  dependence  on  temperature, system size and spin-orbit coupling. We  will consider two models. In the first model, SO coupling
is localized in the tunneling contact and
enters through the spin-dependent tunneling matrix elements. 
In the second model, we consider a spin-conserving contact, taking into account SO interaction in the bulk of the island.

In the limit where the Thouless energy is much smaller than all other characteristic scattering rates, integrating over all diffusion modes of both the diffuson and the cooperon yields a logarithmic dependence on $\Gamma_\varphi$ and $\Gamma_0$ for a sufficiently large spin-orbit splitting $\Delta_{\rm SO}.$ The resulting temperature dependence is very weak, at most logarithmic. In the second model, however, backscattering is strongly suppressed in the limit of very weak SO coupling, $W_{\rm bs} \propto \Delta_{\rm SO}^6.$ This suppression persists in the opposite limit of very large $D/L^2, $ exceeding the characteristic rates of the problem. The dominant contribution then comes from the homogeneous mode with zero diffusion wave vector, $\mathbf q=0.$ In this regime the temperature dependence disappears entirely for $\Gamma_\varphi \gg \Gamma_0+\Gamma_{\rm out}. $

Our most interesting result is the dependence of the backscattering probability $W_{\rm bs}$  on the momentum relaxation rate. As we show below, in the most realistic case of large $E_{\rm Th}$ for the second model,    $W_{bs}$ decreases as scattering within the island becomes stronger ($W_{bs} \propto \tau $). In other words, dirtier samples counterintuitively exhibit stronger topological protection. This finding is consistent with the experiment of Ref.~\cite{Kvon2025}, which showed enhanced topological protection in a strongly localized system.

\section{ Model} 
\begin{figure}[t]
\includegraphics[width=0.9\linewidth]{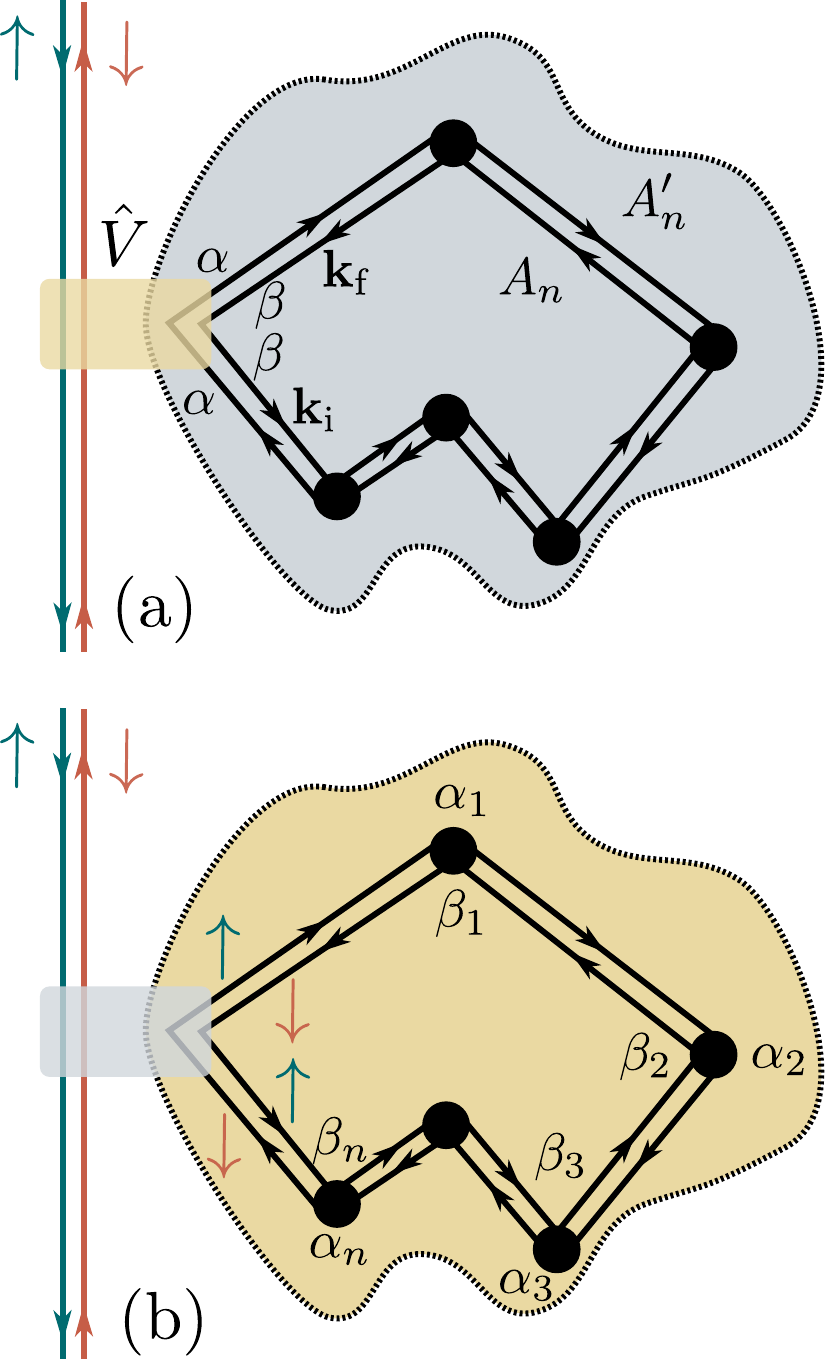}
\caption{ A 1D HES tunnel-coupled to a diffusive  puddle. 
The tunneling region is shown by a rectangle.  Regions where spin-orbit interaction exists are shown in dark yellow.  The two models  under discussion   correspond to     (a) a tunneling contact with SO interaction coupled to a puddle where SO interaction is absent, and (b) a spin-conserving contact coupled to the puddle with bulk SO interaction.      
          }
\label{fig:island1}
\end{figure}

We consider a 1D helical edge tunnel-coupled to an  island  forming in the bulk of a TI due to a long-range potential fluctuation (see Fig.~\ref{fig:island1}).  We assume a point-like tunneling contact placed at point $y=0$ of the HES.  Two  important ingredients of our theory  are the  spin-orbit (SO) interaction and the electron-electron collisions.  Below, we consider two models which differ in the type of SO interaction: (i)  SO coupling exists in the tunneling contact between the HES and the puddle  while it is absent  in the bulk of the puddle; (ii) SO coupling is absent in the contact but exists in the bulk.  We will demonstrate that both models give a logarithmically divergent backscattering rate.

The system is described by the Hamiltonian
\be
H=H_{\rm HES}+H_{\rm 2D}+H_T.
\label{eq:Htotal}
\ee
The Hamiltonian of the helical edge is
\be
H_{\rm HES}=
\int dy\,
\Psi_{\rm 1D}^\dagger(y)
\left(
-i\hbar v_{\rm F}\sigma_z\partial_y
\right)
\Psi_{\rm 1D}(y),
\label{eq:HHES}
\ee
where $v_{\rm F}$ is the Fermi velocity
of the helical edge and
$\Psi_{\rm 1D}^\dagger=(\psi_{\rm 1D,\uparrow}^\dagger,\psi_{\rm 1D,\downarrow}^\dagger)$.
 The Hamiltonian of the island reads
$$
H_{\rm 2D}
=\int\!\! d^2\mathbf r\,
\Psi_{\rm 2D}^\dagger(\mathbf r)
\bigg[
\frac{\mathbf p^2}{2m}
+V(\mathbf r)\\
+\frac{\hbar \alpha_{\rm SO}}{m}
[\boldsymbol{\sigma}\times\mathbf p]_z
\bigg]
\Psi_{\rm 2D}(\mathbf r),
$$
where $\mathbf p=-i\hbar\nabla$,
$m$ is the effective electron mass,
$\Psi_{\rm 2D}^\dagger=(\psi_{\rm 2D,\uparrow}^\dagger,\psi_{\rm 2D,\downarrow}^\dagger)$, $\alpha_{\rm SO} $ is the strength of the Rashba spin-orbit 
interaction, $\boldsymbol{\sigma}=(\hat \sigma_x, \hat \sigma_y) $ is the vector consisting of the Pauli matrices and $V(\mathbf r)$
is the short-range disorder potential:
\be
\langle V(\mathbf r)\rangle=0,
\qquad
\langle V(\mathbf r)V(\mathbf r')\rangle
=\kappa\,\delta(\mathbf r-\mathbf r'),
\label{VVcorr}
\ee
with
\be
\kappa=\frac{\hbar^3}{m\tau},
\qquad
l=v_{\rm 2D}\tau,
\qquad
v_{\rm 2D}=\frac{\hbar k_{\rm F}}{m}.
\label{ltau}
\ee
Here, $\tau$ and $l$ are the elastic
scattering time and mean free path
in the island.
The specific Rashba form is chosen
for definiteness; the qualitative
mechanism considered below does not
rely on this particular form of SO coupling.

The tunneling between the helical edge and the island
is described by the Hamiltonian
\be
H_T=
\sum_{{\mathbf k},k_{\rm e}}
\Psi_{\rm 2D}^\dagger(\mathbf k)
T_{\rm in}(\mathbf k,k_{\rm e})
\Psi_{\rm 1D}(k_{\rm e})
+\mathrm{h.c.},
\label{eq:HTgeneral}
\ee
where
\be
\Psi_{\rm 2D}(\mathbf k)=
\begin{pmatrix}
\psi_{\rm 2D,\uparrow}(\mathbf k)\\
\psi_{\rm 2D,\downarrow}(\mathbf k)
\end{pmatrix}
\ee
is the spinor of the electron states in the island.
To account for the helical nature of the edge states,
we introduce the spinor
\be
\Psi_{\rm 1D}(k_{\rm e})=
\begin{pmatrix}
\psi_{\rm 1D,\uparrow}(k_{\rm e})\\
\psi_{\rm 1D,\downarrow}(-k_{\rm e})
\end{pmatrix},
\ee
whose components correspond to the right- and
left-moving Kramers partners, respectively.
The spin-dependent tunneling matrix reads
\footnote{Strictly speaking, the contact breaks translational invariance and the usual wave vectors $\mathbf k$, $k_{\rm e}$ are not good quantum numbers. Instead, we should use the energy of the electron and, in the case of the 2D puddle, an additional index of degeneracy corresponding to the direction of propagation; it is done below in Eq.\ \eqref{semiclassicalQ}.}
\be
T_{\rm in}(\mathbf k,k_{\rm e})=
\begin{pmatrix}
t_{\uparrow\uparrow}(\mathbf k,k_{\rm e})&
t_{\uparrow\downarrow}(\mathbf k,-k_{\rm e})\\
t_{\downarrow\uparrow}(\mathbf k,k_{\rm e})&
t_{\downarrow\downarrow}(\mathbf k,-k_{\rm e})
\end{pmatrix}.
\ee
The matrix describing the tunneling out of the puddle is given by
\be
T_{\rm out}(k_{\rm e},\mathbf k)
=T_{\rm in}^\dagger(\mathbf k,k_{\rm e}).
\ee

We consider two models of SO interaction.
In the first model, SO coupling is
localized at the tunneling contact and absent in the bulk of the island,
$   \alpha_{\rm SO}=0.$
In the second model, tunneling conserves
spin,  while  SO interaction exists in the bulk of the island: 
$$ t_{\alpha\beta}=t\, \delta_{\alpha\beta}, \quad
\alpha_{\rm SO}\neq 0.$$

The tunneling strength in the second model is characterized by
the dimensionless tunneling transparency:
\be
\gamma=2\pi\nu^{\rm 1D}\nu^{\rm 2D}|t|^2
=\frac{m|t|^2}{2\pi\hbar^3v_{\rm F}},
\label{eq:gamma}
\ee
where
\be
\nu^{\rm 1D}=\frac{1}{2\pi\hbar v_{\rm F}},
\qquad
\nu^{\rm 2D}=\frac{m}{2\pi\hbar^2},
\ee
are the densities of states
of a single helical branch  and 
of a single spin component in the island,
respectively.
In the first model, we define $t$ as follows: $t=\sqrt{\sum_\beta |t_{\alpha \beta}|^2}.$

The corresponding tunneling rates for tunneling into ($\Gamma_{1D\to2D}=\Gamma_{\rm in}$) and out of ($\Gamma_{2D\to1D}=\Gamma_{\rm out}$) the island    are given by 
\aleq{
\Gamma_{\rm out}
&=\frac{\gamma\Delta_{\rm 2D}}{\hbar},
&
\Gamma^{\rm in}
&=\frac{\gamma\Delta_{\rm 1D}}{\hbar},
\label{eq:Gamma-in-out}
}
where
\be
\Delta_{\rm 2D}=\frac{1}{L^2\nu^{\rm 2D}},
\qquad
\Delta_{\rm 1D}=\frac{1}{L_e\nu^{\rm 1D}}
\ee
are the mean level spacings in the island of size $L^2$  
and in the edge  of length $L_e$.

We also assume that there is a bulk escape rate  
\be 
\Gamma_0=\frac{1}{\tau_0}, 
\label{eq:Gamma0}
\ee
which can appear, for example, due to tunneling into other islands or into the substrate. 

The rate $\Gamma_{\rm out}$ is much smaller than the rate $\Gamma_{\rm Th}=\Gamma_{\rm Th},$  while    $\Gamma_0$  can be sufficiently large. Below we  consider  both the $\Gamma \ll \Gamma_{\rm Th}$ and $\Gamma \gg \Gamma_{\rm Th}$ regimes, where $\Gamma = \Gamma_{\rm out} + \Gamma_0$ is the total escape rate from the island. 

We start below with a discussion  of the simplest case $\Gamma_0 \gg \Gamma_{\rm out}$ and later discuss the opposite case of small  $\Gamma_0.$

\subsection{Kubo formula and backscattering probability}

We calculate the conductance in the linear-response
regime using the Kubo formula. We assume that  there are two reservoirs connected to the edge, which is parallel to the $y$ axis ($y=0$ is the position of the tunneling contact). A voltage $V$ is applied
to one of the  reservoirs, while the second reservoir is
grounded.  The corresponding perturbation is
\be
\hat H_V=-eV\hat N_L,
\qquad
\hat N_L=\int_{-\infty}^0 dy\,\hat\rho(y).
\ee
The particle density and current operators of the
helical edge are given by
\aleq{
\hat\rho &=
\psi^\dagger_{\mathrm{1D},\uparrow}
\psi_{\mathrm{1D},\uparrow}
+
\psi^\dagger_{\mathrm{1D},\downarrow}
\psi_{\mathrm{1D},\downarrow},
\\
\hat j &=
v_{\rm F}\left(
\psi^\dagger_{\mathrm{1D},\uparrow}
\psi_{\mathrm{1D},\uparrow}
-
\psi^\dagger_{\mathrm{1D},\downarrow}
\psi_{\mathrm{1D},\downarrow}
\right).
\label{rho-current}
}
The frequency-dependent conductance is given by
\be
\mathcal G_\Omega=
\frac{ie^2}{\hbar}
\int_0^\infty dt\,
e^{i(\Omega+i0)t}
\left\langle
[\hat j(y,t),\hat N_L(0)]
\right\rangle,
\label{Kubo}
\ee
where $y>0$ and the dc limit is obtained by taking the limit
$\Omega\to 0$.

\begin{figure*}[t]
\includegraphics[width=0.9\linewidth]{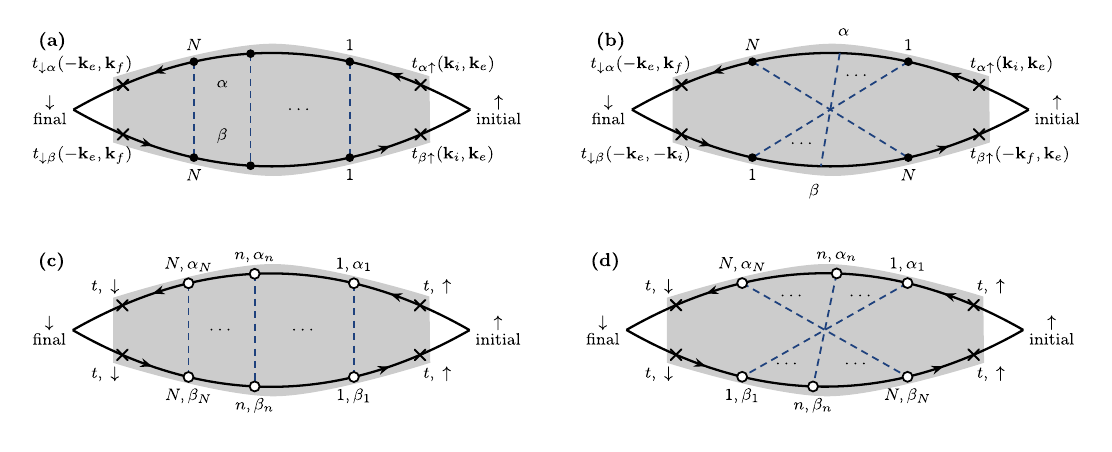}
\caption{Feynman diagrams for electron scattering. Panels (a) and (b) show the ladder (diffuson) and maximally crossed (cooperon) diagrams, respectively, with explicit arguments for the scattering matrices $t$. Panels (c) and (d) show the corresponding diagrams with spin states $\alpha_n, \beta_n$ indexed at each vertex $n = 1, \dots, N$.}
\label{fig:feynman_diagrams}
\end{figure*}

For the ideal helical edge, the Kubo formula, Eq.~\eqref{Kubo}, yields
$\mathcal G_0=e^2/h$. Tunneling into the island produces
a correction associated with backscattering between
the two helical branches. 
A standard calculation allows one to write   the dc conductance  as follows:
\aleq{
G&=\frac{e^2}{h}(1-W_{\rm bs}),
\\
W_{\rm bs}
&=\frac{1}{\hbar^2v_{\rm F}^2}
\int dE\,[-f_{\rm F}'(E)]
\Pi^{\downarrow\uparrow}(E,0).
\label{eq:WbsPi}
}
Here, $f_{\rm F}(E)$ is the Fermi distribution
function, and $\Pi^{\downarrow\uparrow}(E,\Omega)$
is the two-particle spin-flip return kernel
of the island, including the tunneling vertices.
It describes the correlation between propagation
amplitudes for an electron entering the island
from the spin-up helical branch and returning
to the spin-down branch.  Neglecting the energy dependence of  $\Pi^{\downarrow\uparrow}(E,0)$ within the temperature window, we get 
\be
W_{\rm bs}=\frac{\Pi^{\downarrow\uparrow}}{\hbar^2 v_{\rm F}^2},
\label{eq:W-Pi}
\ee
where  $\Pi^{\downarrow\uparrow}=\Pi^{\downarrow\uparrow}(E_{\rm F},0).$ The kernel can be calculated diagrammatically. Here, we consider the so-called  diffuson and cooperon
contributions, represented by  diagrams shown 
in Fig.~\ref{fig:feynman_diagrams}. As we will demonstrate  below by direct calculations for both models of the  SO interaction,  in the absence of dephasing, the diffuson and cooperon contributions have opposite signs:
\be
\Pi_{\rm D}^{\downarrow\uparrow}=
-
\Pi_{\rm C}^{\downarrow\uparrow}\quad{\rm for}\quad \tau_{\varphi} =\infty.
\label{eq:PiDC}
\ee
The relative minus sign reflects destructive
interference between time-reversed backscattering
paths. In the absence of inelastic processes,
time-reversal symmetry ensures their cancellation, $\Pi^{\downarrow\uparrow}=\Pi_{\rm D}^{\downarrow\uparrow}
+
\Pi_{\rm C}^{\downarrow\uparrow}=0,$
so that $W_{\rm bs}=0$.

Next,  we evaluate the backscattering probability
for two models. In the first model, SO coupling
is localized in the tunneling contact and
enters through the spin-dependent tunneling
vertices $t_{\alpha\beta}$.
In the second model, the spin is conserved in the tunneling process,
while SO coupling in the island is incorporated
into the matrix spin-dependent diffuson and cooperon    propagators, $\hat P_{\rm D}$
and $\hat P_{\rm C}, $ respectively.

\subsection{SO coupling in the tunneling contact}

We start with a discussion of the case of a tunneling contact allowing spin flips. 
In this case, an electron moving along the edge with momentum 
$k_{\rm e}$ and spin $\left|\uparrow \right \rangle$ 
tunnels to a bulk state of the puddle, having initial 
momentum $\mathbf k_{\rm i}$ and spin 
$\left|\alpha \right \rangle$ 
($\alpha = \uparrow,\downarrow$) with the amplitude 
$t^{\alpha\uparrow}(\mathbf k_{\rm i},k_{\rm e}),$ 
then propagates diffusively inside the puddle, arrives at 
the initial point with the final momentum $\mathbf k_{\rm f}$ 
and the same spin $\left|\alpha \right \rangle$ and tunnels 
out of the island into the state 
$\left|-k_{\rm e}, \downarrow \right \rangle.$ 
Hence, there are two processes distinguished by the value 
of $\alpha$: a trajectory with 
$\left|\alpha \right \rangle =\left|\uparrow \right \rangle$ 
and the amplitude
$t^{\downarrow\uparrow}(-k_{\rm e},\mathbf k_{\rm f})
a(\mathbf k_{\rm f},\mathbf k_{\rm i})
t^{\uparrow\uparrow}(\mathbf k_{\rm i},k_{\rm e})$ 
and a trajectory with 
$\left|\alpha \right \rangle=\left|\downarrow \right \rangle$ 
and the amplitude 
$t^{\downarrow\downarrow}(-k_{\rm e},\mathbf k_{\rm f})
a(\mathbf k_{\rm f},\mathbf k_{\rm i})
t^{\downarrow\uparrow}(\mathbf k_{\rm i},k_{\rm e}).$ 
Here $t^{\alpha\uparrow}(\mathbf k_{\rm i},k_{\rm e})$ 
and $t^{\downarrow\alpha}(-k_{\rm e},\mathbf k_{\rm f})$ 
describe spin-dependent in- and out-tunneling amplitudes, 
while $a(\mathbf k_{\rm f},\mathbf k_{\rm i})$ is 
the spin-independent amplitude of the diffusive transition 
$\mathbf k_{\rm i}\to\mathbf k_{\rm f}.$ 
Hence, the amplitude $A_n$ is
\be
A_n = \sum\limits_{\alpha=\uparrow,\downarrow}
t^{\downarrow\alpha}(-k_{\rm e},\mathbf k_{\rm f})
a(\mathbf k_{\rm f},\mathbf k_{\rm i})
t^{\alpha\uparrow}(\mathbf k_{\rm i},k_{\rm e}),
\ee
where $n$ stands for $(\mathbf k_{\rm i},\mathbf k_{\rm f}).$

As seen from Fig.~\ref{fig:island1}a, there are trajectories 
involving the same scattering centers and corresponding 
to the transitions $-\mathbf k_{\rm f}\to-\mathbf k_{\rm i}.$ 
The corresponding amplitudes have the form  
$t^{\downarrow\uparrow}(-k_{\rm e},-\mathbf k_{\rm i})
a(-\mathbf k_{\rm i},-\mathbf k_{\rm f})
t^{\uparrow\uparrow}(-\mathbf k_{\rm f},k_{\rm e})$ 
and 
$t^{\downarrow\downarrow}(-k_{\rm e},-\mathbf k_{\rm i})
a(-\mathbf k_{\rm i},-\mathbf k_{\rm f})
t^{\downarrow\uparrow}(-\mathbf k_{\rm f},k_{\rm e}).$ 
Hence,
\be
A_n^\prime = \sum\limits_{\beta=\uparrow,\downarrow}
t^{\downarrow\beta}(-k_{\rm e},-\mathbf k_{\rm i})
a(-\mathbf k_{\rm i},-\mathbf k_{\rm f})
t^{\beta\uparrow}(-\mathbf k_{\rm f},k_{\rm e})
\ee

Introducing the notations $r(\mathbf k)$ and $f(\mathbf k)$
for spin-conserving and spin-flip tunneling processes,
respectively, and taking into account time-reversal
symmetry and the Hermitian character of the tunneling Hamiltonian,
we obtain
\aleq{
t^{\uparrow\uparrow}(\mathbf k,k_{\rm e})
&=t^{\downarrow\downarrow}(-k_{\rm e},-\mathbf k)
=t \, r(\mathbf k),
\\
t^{\uparrow\uparrow}(k_{\rm e},\mathbf k)
&=t^{\downarrow\downarrow}(-\mathbf k,-k_{\rm e})
=t \, r^*(\mathbf k),
\\
t^{\downarrow\uparrow}(\mathbf k,k_{\rm e})
&=-t^{\downarrow\uparrow}(-k_{\rm e},-\mathbf k)
=t\, f(\mathbf k),
\\
t^{\uparrow\downarrow}(k_{\rm e},\mathbf k)
&=-t^{\uparrow\downarrow}(-\mathbf k,-k_{\rm e})
=t\,f^*(\mathbf k).
}

For simplicity, we introduce
the tunneling matrices describing electron transfer
into and out of the puddle:
\aleq{
T_{\rm in}(\mathbf k)
&= t
\begin{pmatrix}
r(\mathbf k) & -f^*(-\mathbf k)\\
f(\mathbf k) & r^*(-\mathbf k)
\end{pmatrix},
\\
T_{\rm out}(\mathbf k)
&= t
\begin{pmatrix}
r^*(\mathbf k) & f^*(\mathbf k)\\
-f(-\mathbf k) & r(-\mathbf k)
\end{pmatrix}.
\label{eq:Tin-Tout}
}
These matrices obey the relations
\aleq{
T_{\rm out}(\mathbf k)
=T_{\rm in}^{\dagger}(\mathbf k),
\quad
T_{\rm in,out}(\mathbf k)
=\sigma_y T_{\rm in,out}^{*}(-\mathbf k)\sigma_y.
}

In the absence of spin-orbit interaction inside the
puddle, the spin-dependent part of the backscattering
amplitude is determined solely by the tunneling
matrices:
\aleq{
\chi_{\mathbf k_{\rm i},\mathbf k_{\rm f}}
&=\frac{1}{t^2}\left[
T_{\rm out}(\mathbf k_{\rm f})
T_{\rm in}(\mathbf k_{\rm i})
\right]_{\downarrow\uparrow}
\\
&=r(-\mathbf k_{\rm f})f(\mathbf k_{\rm i})
-f(-\mathbf k_{\rm f})r(\mathbf k_{\rm i}).
\label{eq:chi-T}
}
For the time-reversed trajectory, the initial and final
momenta are interchanged and reversed. Consequently,
\be
\chi_{\mathbf k_{\rm i},\mathbf k_{\rm f}}
=-\chi_{-\mathbf k_{\rm f},-\mathbf k_{\rm i}}.
\label{eq:chi_TR}
\ee
This relation holds for arbitrary complex and
momentum-dependent amplitudes $r(\mathbf k)$ and
$f(\mathbf k)$.

Let us parametrize the spin-conserving and spin-flip amplitudes as 
\aleq{\label{eq:simplecontact}
&r(\mathbf k)=\cos(\beta_{\mathbf k}/2), \quad f(\mathbf k)=\sin(\beta_{\mathbf k}/2)\,,
\\
&|r(\mathbf k)|^2+|f(\mathbf k)|^2=1,
}
where 
\be
\beta_{\mathbf k}=\alpha_{\rm SO}\xi\,
\mathbf n\cdot\mathbf n_{\rm e} \,.
\ee
Here, $\alpha_{\rm SO}$ characterizes the strength of
the spin-orbit interaction in the contact, $\xi$ is
the characteristic spatial scale of the contact, and
$\mathbf n=\mathbf k/k$ and $\mathbf n_{\rm e}$ are
the unit vectors along the electron momentum in the
puddle and along the edge, respectively.
The parametrization \eqref{eq:simplecontact} describes a momentum-dependent
 spin rotation during tunneling.

Taking the square of the sum of all amplitudes, we find 
the backscattering probability
\be
\begin{aligned}
&W_{\rm bs} = t^4
\sum_{{\mathbf k}_{\rm i}, {\mathbf k}_{\rm f}}
|\chi_{\mathbf k_{\rm i},\mathbf k_{\rm f}}|^2
\left|a(\mathbf k_{\rm f},\mathbf k_{\rm i})
-a(-\mathbf k_{\rm i},-\mathbf k_f)\right|^2.
\end{aligned}
\label{Wbs1}
\ee
In the absence of dephasing, we have 
$a(\mathbf k_{\rm f},\mathbf k_{\rm i})
\equiv a(-\mathbf k_{\rm i},-\mathbf k_f)$ 
and $W_{\rm bs}=0.$

Expanding the integrand in  \eqref{Wbs1}, we may represent it as a sum of two terms, the classical contribution,
$  |a(\mathbf k_{\rm f},\mathbf k_{\rm i})|^2 + |a(-\mathbf k_{\rm i},-\mathbf k_f)|^2 $,  and the interference contribution,  
$ - 2 \mbox{Re } a^*(\mathbf k_{\rm f},\mathbf k_{\rm i}) a(-\mathbf k_{\rm i},-\mathbf k_f) $. These two terms are associated below with the diffuson and cooperon series, respectively.

The above model of the contact, Eq.~\eqref{eq:simplecontact}, leads to 
\be
|\chi_{ \mathbf k_{\rm i},\mathbf k_{\rm f}}|^2=
\sin^2\left[\frac{\beta(\mathbf k_i) + \beta(\mathbf k_f)}{2} \right]
\label{eq:sin-squared}
\ee

In the limit of weak spin-orbit interaction in the contact,
$\alpha_{\rm SO}\xi\ll 1$, the above factor reduces to
\be
|\chi_{\mathbf k_{\rm i},\mathbf k_{\rm f}}|^2
\simeq (\alpha_{\rm SO}\xi/2)^2
\left[(\mathbf n_{\rm i}+\mathbf n_{\rm f})
\cdot\mathbf n_{\rm e}\right]^2 \,.
\label{modelchi}
\ee
Here, $\alpha_{\rm SO}$ has the dimension of inverse length,
and the dimensionless parameter $\alpha_{\rm SO}\xi$
characterizes the typical spin rotation angle in the
contact region. Thus, the backscattering probability
is governed by the square of the spin-orbit coupling
strength and depends on the directions of both the
initial and final momenta in the puddle. We  also notice that the function $\chi_{\mathbf k_{\rm i},\mathbf k_{\rm f}}$ depends in our model  only on the scattering directions, so that one can write  
\be
\chi_{\mathbf k_{\rm i},\mathbf k_{\rm f}}
=\chi( \mathbf n_{\rm i},\mathbf n_{\rm f}).
\label{eq:chi_n}
\ee

Let us now discuss the propagation inside the island.  To this end, we use the semiclassical approach developed in  Ref.~\cite{Dmitriev1997} for an analysis of the weak localization  problem.    We consider the motion of 2D electrons in a random potential \( V(\mathbf{r}) = \sum_i u(\mathbf{r} - \mathbf{R}_i) \), where \( \mathbf{R}_i \) is  the position of the \( i \)-th impurity, and \( u(\mathbf{r}) \) is a single-impurity potential, which is supposed to be short-range. The correlation function of the total potential \( V(\mathbf{r}) \) is given by Eq.\ \eqref{VVcorr}.

Consider a contribution to the amplitude $a(\mathbf k_{\rm f}, \mathbf k_{\rm i})$ from a trajectory involving $N$ scattering events. In the semiclassical approach, the electron, starting at $\mathbf r_0 $ with wave vector 
\begin{equation} \mathbf k_{\rm i}=k_{\rm F} \mathbf n_{\rm i}, \label{semiclassicalQ} \end{equation}
undergoes $N$ scattering events at the points $\mathbf r_1,\dots,\mathbf r_N$ and returns to the initial point $\mathbf r_0 $ with wave vector $\mathbf k_{\rm f}=k_{\rm F} \mathbf n_{\rm f}.$
Here $\mathbf n_{\rm i}= (\mathbf r_1 - \mathbf r_0)/|\mathbf r_1 - \mathbf r_0|$ and  $\mathbf n_{\rm f}= (\mathbf r_0 - \mathbf r_f)/|\mathbf r_0 - \mathbf r_f|$ are the unit vectors directed from  the tunneling point placed at the point $\mathbf r_0$ to the first impurity  and from the last impurity to the point $\mathbf r_0$ (see Fig.~\ref{fig:island1} and panel (a) in Fig.~\ref{fig:feynman_diagrams}).            The squared amplitude of such a route $\mathbf r_0 \to\mathbf r_1 \to \dots \mathbf r_N \to \mathbf r_0$ (diffuson) is given by  \be 
 \int d\mathbf r_1\dots d\mathbf r_N~P(\mathbf r_0-\mathbf r_N)\dots P(\mathbf r_2-\mathbf r_1) P(\mathbf r_1-\mathbf r_0),
\label{eq:return}
\ee where
\aleq{
P(\mathbf{r}) = \kappa G^R(\mathbf{r}, E_F) G^A(\mathbf{r}, E_F) \approx \frac{e^{-r/l}}{2\pi l r}
\label{P}
}
is a classical probability density for an electron starting from the origin, \(\mathbf{r} = 0\), to experience the first collision around the point \(\mathbf{r}\),
and $G^{\rm R,A}$ are retarded and advanced Green's functions 
\aleq{
 G^{R,A}(\mathbf{r}, E_F) =  \int \frac{d^2 \mathbf{k}}{(2\pi)^2}  
 \frac{ \exp(i\mathbf{k}\mathbf{r})}{\left( E_F -\frac{\hbar^2 k^2}{ 2m} \pm \frac{i\hbar}{2\tau} \right)} 
,
\label{GRA}
}
with $l$ and $\tau$ defined  in Eq.\eqref{ltau}. 
In Eq.~\eqref{P}, we used the asymptotic expressions for $G^{\rm R,A},$ valid for
$r \gg k_{\rm F}^{-1}$:
\aleq{
G^{R,A}(\mathbf{r} , E_F) &= \mp \frac{im}{\hbar^2} \frac{1}{\sqrt{2\pi k_F r}} \exp\left(\pm i k_F r   - \frac{r }{2l} \mp i \frac{\pi}{4}\right) .
}

The Green functions \(G^R\) and \(G^A\) describe the divergent and convergent waves, respectively. These waves oscillate rapidly on the scale \(k_F^{-1}\) and their amplitudes decrease slowly on the scale of the order of the mean free path \(l\).
The large value of the parameter $k_F l$ ensures the applicability 
of the semiclassical approach developed in Ref.~ \cite{Dmitriev1997}. 

The result of the summation of diagrams in  Fig.~\ref{fig:feynman_diagrams}a is proportional to the return probability, Eq.~\eqref{eq:return}.  The coefficient appearing in front of this probability deserves special attention. First, we notice that the number of legs   $G^{\rm R}$ and  $G^{\rm A}$ exceeds the number of potential correlators by one.   Thus, the diagrammatic contribution of the form given by Eq.~\eqref{eq:return} should be multiplied by $1/\kappa.$  In order to make Eq.~\eqref{eq:return} dimensionless, we multiply it by  $l^2.$  Recalling the factor  $1/\hbar^2 v_{\rm F}^2$ entering Eq.~\eqref{eq:WbsPi} and  the tunneling  amplitudes indicated  by crosses in Fig.~\ref{fig:feynman_diagrams}, we get the following coefficient       

\be
\frac{|t|^4}
{\hbar^2v_{\rm F}^2\kappa l^2}
=
\frac{4\pi^2\gamma^2}{k_{\rm F}l}.
\label{eq:PiNormalization}
\ee
Here $k_{\rm F}$ is the Fermi momentum
of the island, and we used the dimensionless tunneling transparency $\gamma=2\pi\nu^{\rm 1D}\nu^{\rm 2D}|t|^2.$
The factor $1/k_{\rm F} l,$ which arises in addition to the squared tunneling transparency, has a clear physical sense. The quantity  $l^2/ k_{\rm F} l  = l \lambda_{\rm F}$ is the quantum area to which the electron has to return in order to exit the island.  

Combining all equations together, we find an expression for the backscattering probability  caused by  diffuson diagrams

\be
W_{\rm bs}^{\rm cl}
=
\frac{2\pi^2 \gamma^2}{g}
\int\frac{l^2d^2\mathbf{Q}}{(2\pi)^2}
\frac{P(Q)\zeta(Q)}{1-P(Q)}\,,
\ee
\aleq{ \label{eq:zeta}
\zeta(Q)&=
\left\langle
\frac{|\chi(\mathbf n_{\rm i},\mathbf n_{\rm f})|^2}
{(1+\epsilon+i\mathbf{Q}\cdot\mathbf n_{\rm i}l)
 (1+\epsilon+i\mathbf{Q}\cdot\mathbf n_{\rm f}l)}
\right\rangle \\
&\approx \left\langle
\frac{(\alpha_{\rm SO}\xi/2)^2
\left[(\mathbf n_{\rm i}+\mathbf n_{\rm f})
\cdot\mathbf n_{\rm e}\right]^2}
{(1+\epsilon+i\mathbf{Q}\cdot\mathbf n_{\rm i}l)
 (1+\epsilon+i\mathbf{Q}\cdot\mathbf n_{\rm f}l)}
\right\rangle  \,.
}
is the ballistic factor related to two neighboring paths near the contact and 
\be
P(Q)=\frac{1}{\sqrt{(1+\epsilon)^2 +Q^2 l^2}}
\label{eq:Pq}
\ee
is the Fourier transform of $P(r)$.

The above formulas contain a small regularization factor, $\epsilon \ll 1$, whose appearance may come from several possible physical processes. First, an electron in the island can have a finite lifetime $\tau_0$ (see Eq.~\eqref{eq:Gamma0}). 

For the diffuson, this gives
$$\epsilon= \epsilon_{\rm D}= \frac{\tau}{\tau_0}. $$

The calculation of the cooperon (see Fig.~\ref{fig:feynman_diagrams}b) is fully analogous, with one difference: the value of $\epsilon $ increases due to dephasing, $\tau_{\varphi}=1/\Gamma_{\varphi}$, giving
$$\epsilon = \epsilon_{\rm C}= \tau\left(\frac{1}{\tau_0} + \frac{1}{\tau_\varphi}\right) \,. $$

The average in Eq.~\eqref{eq:zeta} is taken over the directions of $\mathbf n_{\rm i}, \mathbf n_{\rm f}$  and $\mathbf{Q}.$  The ballistic factors   $1/(1+\epsilon \mp i \mathbf{Q} \mathbf n_{\rm i,f} l )$ arise in $\zeta_q$ due to integration of $P( \mathbf r_0- \mathbf r_{\rm i,f})   \exp\big [\pm i\mathbf{Q} (\mathbf r_{\rm i,f} -\mathbf r_0 )      \big ]$ over lengths $|\mathbf r_{i,f} -\mathbf r_0|$ with fixed directions of $\mathbf n_{\rm i, f}.$  In the absence of angle dependence encoded in  $\chi(\mathbf n_{\rm i},\mathbf  n_{\rm f}),$ these factors would give $P^2(Q)$ after angle averaging. In the above  simple model of the contact, the angle-dependent expression for $\chi(\mathbf n_{\rm i},\mathbf  n_{\rm f})$ is given by Eq.\ \eqref{modelchi}. 
In this case
\be
\begin{aligned}
\zeta (Q)&= \zeta_0(1+\epsilon)^{-2} Z\left( \frac{Ql}{1+\epsilon} \right) \,  \\ 
Z(x) & = 
\frac{1}{(1+ x^2) (1+\sqrt{1+ x^2})},
\end{aligned}
\ee
where the quantity defined by \be \zeta_0\equiv 2\big\langle|\chi(\mathbf n_{\rm i},\mathbf n_{\rm f})|^2\big\rangle_{\mathbf n_{\rm i},\mathbf n_{\rm f}}=(\alpha_{\rm SO}\xi)^2/2
\label{eq:zeta0}
\ee is twice the angular average of the two-passage spin-flip probability. 
The calculation of the interference contribution  is fully analogous. In order to take into account finite phase breaking, one has to replace $\epsilon_{\rm D}$ with $\epsilon_{\rm C}.$ 
The backscattering probability becomes
\be
\begin{aligned}
W_{\rm bs}
&= \frac{2\pi^2\gamma^2}{g} l^2 \sum_{{\mathbf{Q}} }  
 \left[  \left.\frac{P(Q) ~\zeta(Q)}{1-P(Q)}\right|_{\epsilon=\epsilon_{\rm D}} 
 - \left. \frac{P(Q) ~\zeta(Q)}{1-P(Q)}\right|_{\epsilon=  \epsilon_{\rm C} }\right] .
\end{aligned}
\ee
The diffusion approximation assumes $Ql\ll1, \epsilon_{\rm D,C} \ll 1,$ and $\zeta_q \approx \zeta_0/2.$ Then, a simple calculation gives
\be
W_{\rm bs}=\frac{\pi\gamma^2\zeta_0}{2g}
\ln{\left(\frac{\epsilon_{\rm C}}{\epsilon_{\rm D}}\right)}=
\frac{\pi\gamma^2(\alpha_{\rm SO}\xi)^2}{4g}
\ln{\left(1+\frac{\tau_0}{\tau_{\varphi}}\right)}
\label{Wbs0}
\ee
As expected, $W_{\rm bs}$ vanishes as $\tau_\varphi \to \infty.$ This expression increases with $\tau_0$ and becomes inapplicable when $\tau_0$ exceeds the Thouless time $\tau_{\rm Th}.$ We discuss this regime below in Sec.~\ref{sec:ZM}.

\subsection{SO interaction in the bulk}

Next, we consider a more  realistic model with  spin-independent tunneling ($t_{\alpha \beta}= t \delta_{\alpha\beta}$ with momentum-independent $t$) and non-zero spin-orbit coupling in the bulk of the island.  

The spin is conserved during tunneling and evolves during diffusive motion in the bulk. Then, both the diffuson and the cooperon become  matrices in spin space and can be decomposed into singlet and triplet channels \cite{Hikami1980}. As before, we use the quasiclassical approach of Ref.~\cite{Dmitriev1997}, extended to systems with spin-orbit coupling in Ref.~\cite{Golub2005}.

Instead of Eq.~\eqref{Wbs1}, we get 

\be
\begin{aligned}
&W_{\rm bs} = t^4
 \sum_{{\mathbf k}_{\rm i}, {\mathbf k}_{\rm f}}
\left|a^{\downarrow \uparrow}(\mathbf k_{\rm f},\mathbf k_{\rm i})
-a^{\downarrow \uparrow}(-\mathbf k_{\rm i},-\mathbf k_f)\right|^2.
\end{aligned}
\label{Wbs1-spin},
\ee
where $a^{\downarrow \uparrow}(\mathbf k_{\rm f},\mathbf k_{\rm i})$ is the amplitude of the process in which the electron enters the island with momentum $\mathbf k_{\rm i}$ and spin $| \uparrow \rangle,$ scatters off $N$ impurities, and returns to the contact with momentum $\mathbf k_{\rm f} $ and spin $| \downarrow \rangle.$ While moving between impurities $n$ and $n+1$, the electron spin rotates---due to SO interaction--- around a direction that depends on the electron momentum $\mathbf k.$       According to  Ref.~\cite{Golub2005}, within the quasiclassical approach, we replace
$\mathbf k \to \mathbf n k_{\rm F},$ where  $\mathbf n= (\mathbf r_{n+1} -\mathbf r_n)/|\mathbf r_{n+1} -\mathbf r_n|.$ Therefore, the amplitude $a^{\downarrow \uparrow}(\mathbf k_{\rm f},\mathbf k_{\rm i})$ also depends on the vectors $n_{\rm i}=(\mathbf r_{1} -\mathbf r_0)/|\mathbf r_{1} -\mathbf r_0|$ and     $n_{\rm f}=(\mathbf r_{0} -\mathbf r_N)/|\mathbf r_{0} -\mathbf r_N|,$ where $\mathbf r_0=0$ is the position of the contact, while $\mathbf r_1$  and $\mathbf r_{N}$ are the positions of the first and last impurities on the trajectory, respectively:
$a^{\downarrow \uparrow}(\mathbf k_{\rm f},\mathbf k_{\rm i})=a^{\downarrow \uparrow}(\mathbf n_{\rm f},\mathbf n_{\rm i}).$

In the presence of spin-orbit coupling, the electron Green's function becomes a matrix in spin space: $G^{R} \to G^{R}~ \hat T,$  $G^{A} \to G^{A}~ \hat T^*.$ Within the quasiclassical approximation \cite{Golub2005}, the spin-rotation matrix $\hat T$
can be written as follows
\aleq{
\hat T(\mathbf r)  &= \!e^{-i\alpha_{\text{so}} [\sigma\times \mathbf r]_z  }
\\
&=
\begin{pmatrix}
     \cos (\alpha_{\text{so}}  r) & e^{-i \phi } \sin (\alpha_{\text{so}}  r) \\
 - e^{i \phi } \sin (\alpha_{\text{so}}  r) & \cos (\alpha_{\text{so}}  r) \\
\end{pmatrix}
 \,.
}
Here   $\alpha_{\text{so}}=-\Omega/v_\text{F}$, $x=r \cos \phi$, and $y=r \sin \phi$. The vector $\mathbf r=(x,y)$ connects two adjacent impurities along the electron trajectory ($\mathbf r= \mathbf r_{n+1} - \mathbf r_{n} $ for the segment between impurities $n$ and $n+1$).
The spin-dependent parts of the clockwise and counterclockwise amplitudes 
are given by
\aleq{
&a^{\downarrow \uparrow}(\mathbf n_{\rm f},\mathbf n_{\rm i}) \propto \langle \downarrow| \hat T (\mathbf r_{0}-\mathbf r_{N}) \ldots \hat T(\mathbf r_{2} - \mathbf r_1)  \hat T(\mathbf r_{1} -\mathbf r_{0}) |\uparrow\rangle  \\
 &a^{\downarrow \uparrow}(\!-\mathbf n_{\rm i},\!-\mathbf n_{\rm f})\!\propto\!  \langle \downarrow\!| \hat T (\!\mathbf r_{0}\!-\!\mathbf r_{1}) \ldots \hat T(\!\mathbf r_{N-1}\!\! -\! \mathbf r_{N})  \hat T(\!\mathbf r_{N} \!-\!\mathbf r_{0}) |\!\uparrow\rangle. 
 \nonumber
}
It is convenient to rewrite the second amplitude using the matrix $\hat G(\mathbf r)$, which is the transpose of $\hat T(-\mathbf r)$:
 $$\hat G(\mathbf r)=\hat T^t(-\mathbf r).$$
This leads to an interchange of the initial and final spins, but the trajectory passes through the same sequence of impurities as in the first amplitude: 
$$a^{\downarrow \uparrow}(\!-\mathbf n_{\rm i},\!-\mathbf n_{\rm f})\!\propto\!  \langle \uparrow\!|\hat G (\!\mathbf r_{0}\!-\!\mathbf r_{N}) \ldots \hat G(\!\mathbf r_{2}\! - \!\mathbf r_1)  \hat G(\!\mathbf r_{1}\! -\!\mathbf r_{0}) |\!\downarrow\rangle. $$

The function $P(\mathbf r)$ becomes a matrix. Since we have two spins that can propagate in two directions, we get four matrices $(4\times4)$:      
\aleq{
&P_{\text{D}1}=P_{0, \rm D} \hat{T} \otimes \hat{T}^\ast \,,
&P_{\text{D}2}=P_{0, \rm D} \hat{G} \otimes \hat{G}^\ast \,,\\
&P_{\text{C}1}= P_{0, \rm C} \hat{T} \otimes \hat{G}^\ast \,,
&P_{\text{C}2}= P_{0, \rm C}\hat{G} \otimes \hat{T}^\ast,}
where
$$P_{0, \rm D}=\frac{e^{-r/l_{\rm D}}}{2\pi l r}\,, \;  P_{0, \rm C}=\frac{e^{-r/l_{\rm C}}}{2\pi l r},$$
   $$l_{\rm D,C}=\frac{l}{1+ \epsilon_{\rm D,C}},~
  $$
  and
  $$\epsilon_{\rm D}=\tau\Gamma_0,~\epsilon_{\rm C}=\tau(\Gamma_0+\Gamma_\varphi).$$

Direct calculation shows that after unitary transformations the matrices $P_{DC,12}$ can be written  in the   standard singlet-triplet basis
\aleq{
&P_{\text{D}1}=R_{\text{D}1} P_{\rm D}(r) R_{\text{D}1}^{-1} \,, 
P_{\text{D}2}=R_{\text{D}2} P_{\rm D}(r) R_{\text{D}2}^{-1} \,, \\
&P_{\text{C}1}=R_{\text{C}1}  P_{\rm C}(r) R_{\text{C}1}^{-1} \,, 
P_{\text{C}2}=R_{\text{C}2}  P_{\rm C}(r) R_{\text{C}2}^{-1} \,, \\
}
 where

\begin{align}
&\frac{P_{\rm D}(r)}{P_{0, \rm D}}=\frac{ P_{\rm C}(r)}{ P_{0, \rm C}}=
\left(
\begin{array}{c|c}
P_{\mathbf{S}} & 
\begin{matrix}
0 \\[-1pt]
0 \\[-1pt]
0
\end{matrix}
\\ \hline
\begin{matrix}
0 & 0 & 0
\end{matrix}
& 1
\end{array}
\right)\,, 
\end{align}
\be
P_{\mathbf{S}}
=
\begin{pmatrix}
 C_0 - S_2 \cos(2\phi)
 & -S_2 \sin(2\phi)
 & 2 i S_1 \cos\phi
 \\[2pt]
- S_2 \sin(2\phi)
 & C_0 + S_2 \cos(2\phi)
 & 2 i S_1 \sin\phi
 \\[2pt]
 -2 i S_1 \cos\phi
 & -2 i S_1 \sin\phi
 & C_0 - S_0
\end{pmatrix}, \nonumber
\ee
and the matrices $R_{C(D),1(2)}$ are given by
\aleq{
R_{\text{D}1}&=R_{\text{D}2}^\ast= \frac{1}{\sqrt{2}}
\begin{pmatrix}
0 & 0 & 1 & 1 \\
 1 & -i & 0 & 0 \\
 1 & i & 0 & 0 \\
 0 & 0 & -1 & 1 \\
\end{pmatrix}
\,,  \\
R_{\text{C}1}&= R_{\text{C}2}^\ast=\frac{1}{\sqrt{2}}
\begin{pmatrix}
 1 & -i & 0 & 0 \\
 0 & 0 & -1 & -1 \\
 0 & 0 & -1 & 1 \\
 -1 & -i & 0 & 0 \\
\end{pmatrix} 
 \,. 
\label{RDRC}
}

Here
\aleq{
  C_0(r)&=\cos (r\alpha_\text{SO})^2 \,,\\
  S_0(r)&=  S_2(r)=\sin (r\alpha_\text{SO})^2 \,,\\
  S_1(r)&=i \cos (r\alpha_\text{SO}) \sin(r\alpha_\text{SO}) \,,\\
\label{eq:Cr-Sr}
}

Taking now the Fourier transform,
$$P_{\rm D,C}(Q)=\int d^2r P_{\rm D,C}(r) e^{-i \mathbf{Q} \mathbf r},$$ with $\mathbf{Q} \mathbf r=Q r\cos{(\phi-\phi_q)},$ we get

\aleq{
P_{\text{D}1} (q)&=R_{\text{D}1} P(\epsilon_{\rm D}) R_{\text{D}1}^{-1} \,, ~
P_{\text{D}2}(q)=R_{\text{D}2} P(\epsilon_{\rm D}) R_{\text{D}2}^{-1} \,, 
\\
P_{\text{C}1}(q)&=R_{\text{C}1} P(\epsilon_{\rm C}) R_{\text{C}1}^{-1} \,, ~
P_{\text{C}2}(q)=R_{\text{C}2} P(\epsilon_{\rm C}) R_{\text{C}2}^{-1} \,, \\
}
where
\begin{align} \label{Pepsilon}
&\hat P(\epsilon,\mathbf q)=
\left(
\begin{array}{c|c}
P_{\mathbf{S}}(\epsilon,\mathbf q) & 
\begin{matrix}
0 \\[-1pt]
0 \\[-1pt]
0
\end{matrix}
\\ \hline
\begin{matrix}
0 & 0 & 0
\end{matrix}
& \bar C_0+\bar S_0 
\end{array}
\right)\,, 
\end{align}
and
\begin{equation*}
P_{\mathbf S}^{(q)}=
\begin{pmatrix}
 \bar C_0-\bar S_2\cos 2\phi_q &
 -\bar S_2\sin 2\phi_q & 2i\bar S_1\cos\phi_q\\
 -\bar S_2\sin 2\phi_q &
 \bar C_0+\bar S_2\cos 2\phi_q & 2i\bar S_1\sin\phi_q\\
 -2i\bar S_1\cos\phi_q & -2i\bar S_1\sin\phi_q &
 \bar C_0-\bar S_0
\end{pmatrix}.
\end{equation*}
Here   $\bar C_0,~  \bar S_0,~\bar S_1,$   and $\bar S_2$ are the Fourier transforms  of  $P_{0} C_0(r),~ P_{0}S_0(r),~P_{0} S_1(r),$   and $P_{0}S_2(r),$  respectively, with  $P_{0}=P_{\rm 0,D}$ for the diffuson and $P_{0}=P_{\rm 0,C}$ for the cooperon. 
The corresponding analytical expressions are quite cumbersome, so that we present them in the Appendix ~\ref{app:Fourier}.  We introduce there  (and use below) dimensionless parameters \be 
q= Q l, ~\alpha=\alpha_{\text{so}} l,
\label{eq:dimensionless}
\ee
Matrices $R_{\text{D}i},R_{\text{C}i}$ ($i=1,2$) are given by Eq.~\eqref{RDRC}.

The $\mathbf q$-dependent spin-flip return kernel, describing
the transition from $|\uparrow\rangle$ to $|\downarrow\rangle$,
is given by the sum of the diffuson and cooperon contributions,
\aleq{ \nonumber
W_{\downarrow\uparrow}(\mathbf q)
=\left(\hat W_{\text{D}1}\right)_{14}
+\left(\hat W_{\text{D}2}\right)_{41}
+\left(\hat W_{\text{C}1}\right)_{23}
+\left(\hat W_{\text{C}2}\right)_{32},
}
where the matrices $W_{\text{D(C),}1(2)}$
are expressed in terms of the ``matrix return probability''
\be
\hat W(\epsilon,\mathbf q)=\frac{\hat P^3}{1-\hat P} \,
\label{eq:hatW}
\ee
in the following way
\aleq{
\hat W_{\text{D}1}&=R_{\text{D}1} \hat W(\epsilon_{\rm D}) R_{\text{D}1}^{-1} \,, \,
\hat W_{\text{D}2}=R_{\text{D}2} \hat W(\epsilon_{\rm D}) R_{\text{D}2}^{-1} \,, \\
\hat W_{\text{C}1}&=R_{\text{C}1} \hat W(\epsilon_{\rm C}) R_{\text{C}1}^{-1} \,, \,
\hat W_{\text{C}2}=R_{\text{C}2} \hat W(\epsilon_{\rm C}) R_{\text{C}2}^{-1} \,, \\
}
Here $\hat P$ is given by Eq.~\eqref{Pepsilon} with $\epsilon=\epsilon_{\rm D}$ for the diffuson and $\epsilon=\epsilon_{\rm C}$ for the cooperon. The calculation yields
\aleq{
\left(W_{\text{D}1}\right)_{14}&=\left(W_{\text{D}2}\right)_{41}=w (\epsilon_{\rm D},\mathbf q) \,,  \\
\left(W_{\text{C}1}\right)_{23}&=\left(W_{\text{C}2}\right)_{32}=-w(\epsilon_{\rm C},\mathbf q)\,,
}
where the function
\be w(\epsilon,\mathbf q)=\frac{1}{2}(W_{44}-W_{33})
\ee
is expressed in terms of  matrix elements of  $\hat W(\epsilon).$ Using   Eqs.~\eqref{Pepsilon} and \eqref{eq:hatW}, we find

\begin{align}
\label{w-exact}
&w(\epsilon,\mathbf q)={}2\bar{S}_1^2-\bar{S}_0(2\bar{C}_0+1)
+\frac{\bar{S}_0}{(\bar{C}_0-1)^2-\bar{S}_0^2}
\\
+&\frac{2\bar{S}_1^2}{(\bar{C}_0-\bar{S}_0-1)((\bar{C}_0-\bar{S}_0-1)(\bar{C}_0-\bar{S}_2-1)-4\bar{S}_1^2)
}
.
\nonumber
\end{align}

Finally, integrating over $\mathbf q,$ we arrive at the following expression for the backscattering probability
\aleq{W_{\rm bs}=
\frac{\Pi^{\downarrow\uparrow}}
{\hbar^2v_{\rm F}^2}
=
\frac{\pi^2\gamma^2}{g}\int\frac{d^2\mathbf q}{(2\pi)^2}
W_{\downarrow\uparrow}(\mathbf q)
\label{eq:Wbs-int}
}
Here,
\aleq{
\label{Wbs}
W_{\downarrow\uparrow}(\mathbf q)
=2\left[w(\epsilon_{\rm D},\mathbf q)-w(\epsilon_{\rm C},\mathbf q)\right]\,,
}
In the absence of dephasing, $\epsilon_{\rm D}=\epsilon_{\rm C}$, and $W_{\downarrow\uparrow}=0$.

The integral over $\mathbf q$ entering  Eq.~\eqref{eq:Wbs-int} can be calculated exactly within the diffusion approximation $$q\ll1,~\alpha\ll1,~\epsilon \ll 1,$$ 
when the function  $w(\epsilon,\mathbf q)$ simplifies to 
\aleq{
\label{w-approx}
w(\epsilon,\mathbf q)=\frac{8\alpha^2}{q^2+2\epsilon}~
\frac{4\alpha^2-q^2+2\epsilon}
{(q^2+2\epsilon-2\alpha^2)^2
+4\alpha^2(7\alpha^2+8\epsilon)}
}
(here, we assume $q^2\sim \alpha^2 \sim \epsilon $).
Integrating Eq.~\eqref{w-approx} over  $\mathbf q$ gives:
\aleq{
\label{wq}
\int \frac{d^2\mathbf q}{(2\pi)^2} ~w(\epsilon,\mathbf q) =&G \left(\frac{\alpha^2}{\epsilon} \right)\,, }
where 
\aleq{
G(Z)=& \frac{1}{8 \pi }\log \left[(1+4Z)(1+2Z)\right] -\frac{3 \sqrt{Z}}{8 \sqrt{7 Z+8}} \\
&-\frac{3 \sqrt{Z} \arctan\left(\frac{Z-1}{\sqrt{Z (7 Z+8)}}\right)}{4 \pi  \sqrt{7 Z+8}} 
}
The asymptotics of the function $G$ are given by
\aleq{
 G(Z)\approx \left\{ \begin{array}{cc}
 \frac{4}{10 \pi} Z^3,    &\text{for}~ Z\ll1 \\
\frac{1}{4\pi}\log Z-0.09,    & \text{for}~Z\gg 1 
\end{array} \right.
}

Finally, we arrive at the following expression  for  the
backscattering probability
\aleq{
W_{\rm bs} 
=&\,\frac{2\pi^2\gamma^2}{g}
\left[
G\!\left(\frac{\Gamma_{\rm SO}}{4\Gamma_0}\right)
-
G\!\left(\frac{\Gamma_{\rm SO}}{4\Gamma_0+ 4\Gamma_\varphi}\right)
\right] .
}
Here
\be
\Gamma_{\rm SO}={4\alpha^2}/{\tau}
=4\alpha_{\rm SO}^2 v_{\rm 2D}^2\tau
\label{eq:DP-rate}
\ee
is the bulk D'yakonov--Perel' relaxation rate of the out-of-plane
spin polarization. We use $\alpha=\alpha_{\rm SO}l$ and
$l=v_{\rm 2D}\tau$ for propagation inside the island.
The corresponding spin-relaxation tensor is given in
Eq.~\eqref{eq:ZMbulk-spin-rates}.
For $\Gamma_0+\Gamma_\varphi\ll\Gamma_{\rm SO}$, we recover the logarithmic dependence of Eq.~\eqref{Wbs0}, with the prefactor appropriate to bulk SO coupling:
\be
W_{\rm bs} \simeq
\frac{\pi\gamma^2}{2g}
\log\!\left(\frac{\Gamma_0+\Gamma_\varphi}{\Gamma_0}\right).
\label{eq:Wbs-clean}
\ee
In the opposite limit, $\Gamma_{\rm SO}\ll\Gamma_0$, the small-$Z$
expansion yields
\aleq{
W_{\rm bs} 
\simeq&\,\frac{\pi\gamma^2}{80g}\,
\Gamma_{\rm SO}^{3}
\left[\frac{1}{\Gamma_0^{3}}
-\frac{1}{(\Gamma_0+\Gamma_\varphi)^{3}}\right].
\label{eq: Wbs-dirty}
}
At fixed $\Gamma_0$, $\Gamma_\varphi$, and $\tau$, the cubic dependence
on $\Gamma_{\rm SO}$ in Eq.~\eqref{eq: Wbs-dirty} gives
$W_{\rm bs}\propto\alpha_{\rm SO}^6$ for weak uniform SO coupling.
This power is consistent with the spin-flip energy scale obtained
by Aleiner and Fal'ko for a confined two-dimensional electron gas
\cite{AleinerFalko2001}. For uniform SO coupling linear in momentum,
a local spin rotation eliminates the first-order term. The
second-order term preserves the out-of-plane spin projection, so
the leading spin-flip amplitude is cubic in the coupling. In our
return probability this yields the sixth power after squaring.

Let us make a  comment about Eq.~\eqref{w-approx} which  has a simple physical interpretation. Using Eq.~\eqref{Pepsilon} in the diffusion approximation, we can expand
the operator $1- \hat P$ in the denominator of Eq.~\eqref{eq:hatW} as follows
\begin{align}
\nonumber
&1-\hat P
\\
&=
\begin{pmatrix}
 2 \alpha ^2+\frac{q^2}{2}+\epsilon  & 0 & -2 i \alpha  q_x & 0 \\
 0 & 2 \alpha ^2+\frac{q^2}{2}+\epsilon  & -2 i \alpha  q_y & 0 \\
 2 i \alpha  q_x & 2 i \alpha  q_y & 4 \alpha ^2+\frac{q^2}{2}+\epsilon  & 0 \\
 0 & 0 & 0 & \frac{q^2}{2}+\epsilon  \\
\end{pmatrix}  \nonumber
\\
&=  \epsilon+ \frac{( q_x+\hat A_x)^2}{2}+ \frac{( q_y+\hat A_y)^2}{2} \,,
\label{eq:1-P}
\end{align}
where the matrices $A_{x,y}$ are given by
\be
A_x\!=\!\!
\begin{pmatrix}
 0 & 0 & -i 2 \alpha  & 0 \\
 0 & 0 & 0 & 0 \\
 i 2 \alpha  & 0 & 0 & 0 \\
 0 & 0 & 0 & 0 \\
\end{pmatrix}\!,
A_y\!=\!\!
\begin{pmatrix}
 0 & 0 &  0 & 0 \\
 0 & 0 & -i 2 \alpha & 0 \\
0  & i 2 \alpha & 0 & 0 \\
 0 & 0 & 0 & 0 \\
\end{pmatrix}. 
\label{eq:Axy}
\ee
Equation~\eqref{eq:1-P} contains a $(3\times 3)$ triplet block described by a ``spin'' vector $\mathbf S$ and a decoupled $(1\times 1)$ singlet block described by a ``concentration'' $n$. The quantities $\mathbf S$ and $n$ satisfy the diffusion equation below, where we assume $\alpha \ll 1$ and neglect small terms that lead to spin-charge mixing \cite{Burkov2004}:
\be
\left[\epsilon+ \frac{( q_x+\hat A_x)^2}{2}+ \frac{( q_y+\hat A_y)^2}{2} \right] 
\begin{pmatrix}
    S_x \\ S_y \\S_z \\n
\end{pmatrix} = 
\begin{pmatrix}
 0 \\ 0 \\1 \\1
\end{pmatrix} \,.
\label{eq:spin-diffusion}
\ee
The right-hand side  of this equation describes a flux of particles injected with  ``spin'' aligned along the $z$ axis ($n=S_z=1$). The initial density matrix, $$\hat \rho = (n + \mathbf S \boldsymbol {\sigma})/2=\begin{pmatrix} 1 &0 \\ 0& 0\end{pmatrix}, $$ has only one nonzero element, $\rho_{11}.$ The particles that exit with flipped spin are described by the density-matrix element \be w(\epsilon,\mathbf q)=\rho_{22}= \frac{n-S_z}{2}.
\label{eq:wq-spin}
\ee 
From Eq.~\eqref{eq:spin-diffusion}, we obtain
\aleq{
\label{eq:nSz}
S_z=&\frac{2(q^2+4 \alpha ^2+2 \epsilon)}{\left( q^2+2(\epsilon -\alpha ^2)\right)^2+4 \left(7 \alpha ^4+8 \alpha ^2 \epsilon \right)},\\
n=&\frac{2}{q^2+2 \epsilon} .
}
Substituting these expressions into Eq.~\eqref{eq:wq-spin}, we reproduce Eq.~\eqref{w-approx}.
Equation~\eqref{eq:nSz} shows that the singlet component $n$ is insensitive to spin-orbit coupling, whereas the triplet is affected by spin relaxation. For $\alpha =0,$ we obtain
$n=S_z,$ which immediately gives ${w(\epsilon,\mathbf  q)=0}$.

\begin{figure}[t]
\includegraphics[width=0.9
\linewidth]{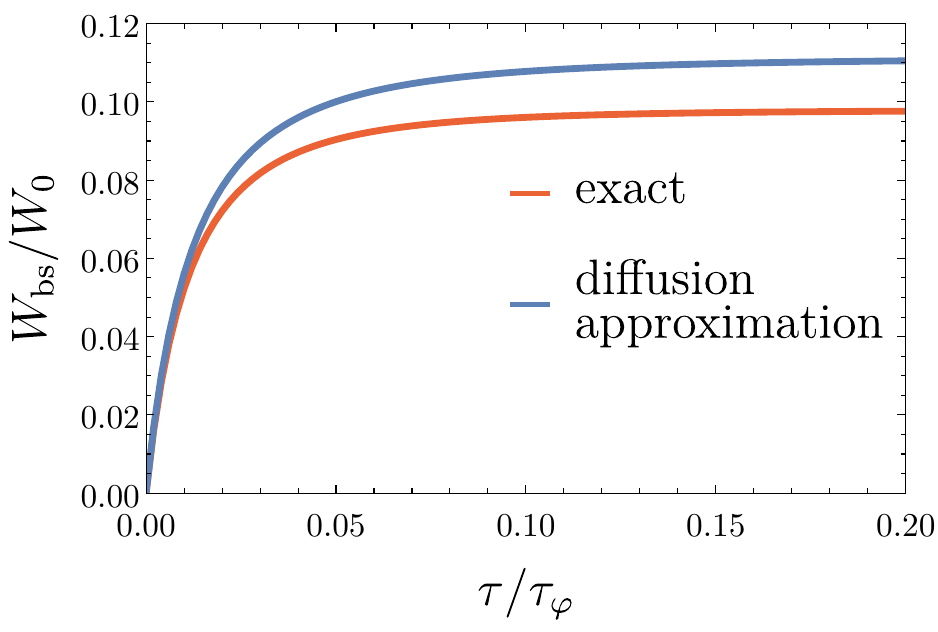}
\caption{ \label{fig:exact}Normalized backscattering rate ($W_0=\pi^2\gamma^2/g$) as a function of the dimensionless dephasing rate $\tau/\tau_{ \varphi}$ at fixed values of $\tau/\tau_0=10^{-2}$ and  $\alpha=0.2$. The red curve shows the exact result from Eq.~\eqref{w-exact}. The blue curve shows the result in the diffusion approximation, Eq.~\eqref{w-approx}.
          }
\end{figure}

We also performed an exact  numerical integration over $\mathbf q$ in Eq.~\eqref{eq:Wbs-int}. The result   is shown  in Fig.~\ref{fig:exact} as a function of $\tau/\tau_{\varphi}$ together with the calculation within the diffusion approximation. As expected, the diffusion approximation  works better for larger $\tau_{\varphi}.$  

Before closing this section, we will draw an important conclusion related to the role of disorder, which is characterized  by a momentum relaxation time $\tau.$  As follows from  Eq.~\eqref{eq:Wbs-clean},  $W_{\rm bs} \propto 1/\tau$ for $\tau \to  \infty,$ so that very clean samples provide good topological protection, which is the expected result. Much more surprising is the opposite case of very dirty systems, $\tau \to 0$. In this case, the asymptotics of Eq.~\eqref{eq: Wbs-dirty} apply, which gives $W_{\rm bs} \propto \tau^2$. We see that, remarkably, very dirty samples also provide very good topological protection. Physically, this is explained by the slowing down of the spin relaxation rate via the Dyakonov–Perel mechanism (see Eq.~\eqref{eq:DP-rate}).      

\section{Zero-mode contribution}\label{sec:ZM}

In the previous sections, we integrated over the momenta of the diffusion modes.  
Actually,   the diffusion spectrum
is discrete, with a characteristic Thouless energy
$E_{\rm Th}=\hbar D/L^2=\hbar \Gamma_{\rm Th},$ 
so that  the momentum integral must  be replaced
by a sum over the corresponding diffusion
eigenmodes:
\begin{equation}
\int\frac{d^2\mathbf Q}{(2\pi)^2}\ \longrightarrow
\frac{1}{A}\sum_{\mathbf Q},\quad
\int\frac{d^2\mathbf q}{(2\pi)^2}\ \longrightarrow
\frac{l^2}{A}\sum_{\mathbf q}.\,
\end{equation}
Here, $A=L^2.$  

The calculations presented above are valid provided that $\Gamma_{\rm Th} \ll {\rm max}~[\Gamma_{0},\Gamma_{\rm out}]. $ Here, we consider   the opposite case of  very large  $E_{\rm Th},$ focusing on the  contribution from $\mathbf Q=0$ (the so-called zero mode).  We will  no longer assume that $\Gamma_0 $ is larger than $\Gamma_{\rm out},$ considering below an arbitrary relation between  $\Gamma_0$ and $\Gamma_{\rm out}.$  Then,  we need to redefine $\epsilon_{\rm D, C}$:
\be
\epsilon_{\rm D} \to \tau (\Gamma_{0}+\Gamma_{\rm out}),\quad \epsilon_{\rm C} \to \tau (\Gamma_{0}+\Gamma_{\rm out} +\Gamma_{\varphi}).
\label{eq:epsilons-new}
\ee
As in the previous sections, we will consider two cases relating to SO interaction in the lead and in the bulk.

\subsection{ SO interaction in the lead}\label{sec:ZMlead}
Let us start by writing the diffusion equation for the diffuson channel with appropriate tunneling   sources. Similar to Eq.~\eqref{eq:spin-diffusion}, we introduce the charge density $n (\mathbf{r})$ and the spin density $\mathbf{S}(\mathbf{r})$, which obey   
\aleq{
-D\Delta n (\mathbf{r})+ \Gamma_0 n (\mathbf{r}) &= \delta(\mathbf{r})[J_\text{in} - A \Gamma_{\rm out}n(0)] \,, \\
-D\Delta \mathbf{S}(\mathbf{r}) + \Gamma_0 \mathbf{S}(\mathbf{r}) &= \delta(\mathbf{r})[J_\text{in} \hat{M}_\text{i} \mathbf{e}_\text{z} - A \Gamma_{\rm out}\mathbf{S} (0)],
\label{eq:spin-diff}
}
where  $n(0)$ and $\mathbf S(0)$ are densities at the position of the contact,  and  
\be
J_\text{in} = 2 \pi \gamma J_\text{edge}
\ee 
is the tunneling flux, which is given by the product of the tunneling transparency $\gamma$ and the edge current
\be J_\text{edge}=n_\mathrm{1D} v_\mathrm{1D} \,.
\ee
We assume here an arbitrary relation between $\Gamma_0$ and $\Gamma_{\rm out}$
and introduce a momentum-dependent tunneling spin-rotation matrix 
\aleq{
\hat M(\mathbf{k})=
\begin{pmatrix}
    \cos \beta_\mathbf{k} &0&\sin \beta_\mathbf{k} \\
    0 & 1 & 0 \\
   - \sin \beta_\mathbf{k} & 0 &\cos \beta_\mathbf{k} \\
\end{pmatrix},
}
 that acts on the spin density $\mathbf S,$ describing
the rotation of the spin polarization associated with
tunneling.  Denoting    $\hat M_{\rm i}=\hat M(\mathbf k_{\rm i})$ and  $\hat M_{\rm f}=\hat M(\mathbf k_{\rm f}),$ we find that the tunneling factor  $|\chi_{ \mathbf k_{\rm i},\mathbf k_{\rm f}}|^2$ introduced above and expressed through the matrices $\hat T_{\rm in,out}$  (see Eq.~\eqref{eq:chi-T})  can also be expressed in terms of $\hat M_{\rm i,f} $

\aleq{|\chi_{ \mathbf k_{\rm i},\mathbf k_{\rm f}}|^2= 
\frac{1}{2}\left[1-\left(\hat M_\text{f} \hat M_\text{i}\right)_\text{zz}\right].}
The backscattering probability in the diffusion channel can be expressed via the diagonal element of the density  matrix,  
\be
\rho_{\downarrow \downarrow}=\frac{n(0)-\left(\hat M_\text{f} \mathbf{S}(0)\right)_\text{z}}{2},
\ee
as follows: $W_{\rm bs}^{\rm D}= J_{\rm bs}^{\rm D}/J_{\rm edge},$ where \be
J_{\rm bs }^{\rm D}= \Gamma_{\rm out} A \rho_{\downarrow \downarrow} 
\ee

Solving  Eqs.~\eqref{eq:spin-diff},   combining all equations together,  and averaging over the directions of $\mathbf k_{\rm i,f}$, we arrive at the following expression

\begin{equation}
W_{\rm bs}^{\rm D} =
\pi\gamma
\frac{
\Gamma_{\rm out} 
\displaystyle \sum_{\mathbf Q}
\frac{1}{DQ^2+\Gamma_0}
\left \langle1-\left(\hat M_\text{f}\hat M_\text{i}\right)_{\text{zz}}\right \rangle_{ \mathbf  n_{\rm  i}, \mathbf n_{\rm  f} }
}{
1+\Gamma_{\rm out}
\displaystyle \sum_{\mathbf Q}
\frac{1}{D Q^2+\Gamma_0}
}.
\end{equation}

In the zero-mode limit, $Q=0$,

\aleq{
W_{\rm bs}^{\rm D} &=
\pi\gamma
\frac{\Gamma_{\rm out}}
{\Gamma_0+\Gamma_{\rm out}}
\left\langle 
1-\left[\hat M_\text{f}\hat M_\text{i}\right]_{\text{zz}}
\right \rangle_{\rm i,f} \\
&=\pi\gamma \frac{(\alpha_{\rm SO} \xi)^2}{2}
\frac{\Gamma_{\rm out}}
{\Gamma_0+\Gamma_{\rm out}}
}
Here, we used Eq.~\eqref{eq:zeta0}. The cooperon contribution, $W_{\rm bs}^{\rm C},$ has a different sign   and contains also $\Gamma_{\varphi}$ in the denominator. Hence, the full probability, including the cooperon contribution, within the zero-mode approximation reads
\begin{align}
W_{\rm bs}
=
\frac{\pi (\alpha_{\rm SO} \xi)^2  \gamma }{2}
\left[\frac{\Gamma_{\rm out}}{\Gamma_0+\Gamma_{\rm out}}
-\frac{\Gamma_{\rm out}}{\Gamma_0+\Gamma_{\rm out}+\Gamma_\varphi}\right]
\label{eq:ZMlead-total}
 \end{align}

\subsection{SO interaction in the bulk}\label{sec:ZMbulk}

We now consider spin-conserving tunneling and uniform Rashba SO
interaction in the island. As in Eq.~\eqref{eq:spin-diff}, the
stationary diffuson densities obey
\begin{align}
&(-D\nabla^2+\Gamma_0)n
 =\delta^{(2)}(\mathbf r-\mathbf r_0)
 \left[J_{\rm in}-A\Gamma_{\rm out}n(\mathbf r_0)\right],
 \label{eq:ZMbulk-charge}\\
&\left[-D\sum_{j=x,y}\mathcal D_j^2+\Gamma_0\right]\mathbf S
 =\delta^{(2)}(\mathbf r-\mathbf r_0)\nonumber\\
&\hspace{12mm}\times
 \left[J_{\rm in}\mathbf e_z-A\Gamma_{\rm out}\mathbf S(\mathbf r_0)\right],
 \label{eq:ZMbulk-spin}
\end{align}
where $\mathbf r_0$ is the contact position. The delta function at the
boundary is understood as a source normalized to unity over the island.
The covariant derivatives follow from the triplet block of
Eqs.~\eqref{eq:1-P} and \eqref{eq:Axy}, after restoring dimensions
according to Eq.~\eqref{eq:dimensionless}:
\be
\mathcal D_x=\partial_x+2\alpha_{\rm SO}J_y,\qquad
\mathcal D_y=\partial_y-2\alpha_{\rm SO}J_x,
\ee
where $J_i\mathbf S=\mathbf e_i\times\mathbf S$.
In an unbounded system, the corresponding relaxation tensor for a
spatially uniform spin is
\be
\hat\Gamma_{\rm s}^{\rm bulk}
=\operatorname{diag}(\Gamma_{\rm SO}/2,\Gamma_{\rm SO}/2,
\Gamma_{\rm SO}),
\label{eq:ZMbulk-spin-rates}
\ee
with $\Gamma_{\rm SO}$ given by Eq.~\eqref{eq:DP-rate}.
In a confined island, however, a spatially uniform spin does not obey
the spin-conserving reflecting boundary condition
\cite{AleinerFalko2001,Burkov2004,Lyubinskiy2006,GalitskiBurkovDasSarma2006}
\be
\left.\partial_{\mathbf n}n\right|_{\partial A}=0,\qquad
\left.\sum_j n_j\mathcal D_j\mathbf S\right|_{\partial A}=0
\label{eq:ZMbulk-boundary}
\ee
away from the contact; here $\mathbf n$ is the outward unit normal.
Consequently, the bulk tensor \eqref{eq:ZMbulk-spin-rates} cannot
be used directly in the zero-mode approximation.

Let $L=\sqrt A$ be the characteristic size of the island. We
introduce the dimensionless SO parameter and total loss rate
\be
 a=2\alpha_{\rm SO}L,\qquad
 \Gamma=\Gamma_0+\Gamma_{\rm out}.
\label{eq:ZMbulk-definitions}
\ee
We assume $|a|\ll1$ and $\Gamma,\Gamma_\varphi\ll\Gamma_{\rm Th}$.

The qualitative dependence of the spin relaxation rates on the characteristic parameters of the problem is not very sensitive to the shape of the island or the position of the contacts, whereas only the numerical geometric factors may vary. Therefore, we provide estimates for the simplest case of a disk-shaped island with a contact at its center.
The lowest spin modes are approximately uniform in a locally rotated
spin frame. The rotation removes the terms linear in the SO coupling
from the covariant derivatives. The second-order connection acts on
in-plane spin and leaves the out-of-plane spin unchanged, whereas the
third-order connection also rotates the out-of-plane spin. Eliminating
the fast spatial modes gives the leading relaxation rates
\cite{AleinerFalko2001,Lyubinskiy2006}
\aleq{
\Gamma_\perp \simeq c_\perp\Gamma_{\rm Th}a^4,\quad
\Gamma_\parallel\simeq c_\parallel\Gamma_{\rm Th}a^6,
\label{eq:ZMbulk-confined-rates}
}
where $c_\perp$ and $c_\parallel$ are dimensionless coefficients
that depend on the island shape. To leading order in each spin sector, the effective
relaxation tensor is
\be
\hat\Gamma_{\rm s}^{(0)}=
\operatorname{diag}(\Gamma_\perp,\Gamma_\perp,\Gamma_\parallel).
\label{eq:ZMbulk-effective-tensor}
\ee
Here the subscripts refer to spin components transverse and parallel
to the $z$ axis, respectively.

The same local rotation acts at the contact on both the injected spin
and the spin component detected on escape. Let $r_0=|\mathbf r_0|$,
$\eta=r_0/L$, and $\theta=a\eta$. The two projections give weights
$\sin^2\theta$ and $\cos^2\theta$ for the transverse and longitudinal
spin modes, respectively. The backward flux is
$A\Gamma_{\rm out}[n(\mathbf r_0)-S_z(\mathbf r_0)]/2$. Dividing by
the incident edge flux and using $J_{\rm in}=2\pi\gamma J_{\rm edge}$
from Sec.~\ref{sec:ZMlead} gives the diffuson contribution
\aleq{
W_{\rm bs}^{\rm D}&\simeq\pi\gamma\Gamma_{\rm out}F_0(\Gamma),\\
F_0(\Gamma)&=\frac{1}{\Gamma}-\frac{\sin^2\theta}{\Gamma+\Gamma_\perp}
-\frac{\cos^2\theta}{\Gamma+\Gamma_\parallel}.
\label{eq:ZMbulk-classical}
}
The kernel $F_0$ retains the leading slow-mode profiles. Corrections
to those profiles and contributions from fast diffusion modes are
omitted. The explicit spin rotation and the contact projection are
derived in Appendix~\ref{app:ZMbulk}.

The cooperon has the opposite sign [Eq.~\eqref{eq:PiDC}] and acquires
the additional decay rate $\Gamma_\varphi$ [Eq.~\eqref{eq:epsilons-new}].
The total zero-mode contribution is
\be
W_{\rm bs}\simeq\pi\gamma\Gamma_{\rm out}
\left[F_0(\Gamma)-F_0(\Gamma+\Gamma_\varphi)\right].
\label{eq:ZMbulk-total}
\ee
It vanishes for $\Gamma_\varphi=0$ or $a=0$.

For $\Gamma_\perp\ll\Gamma\leq\Gamma+\Gamma_\varphi\ll\Gamma_{\rm Th}$,
the leading weak-SO result can be expressed in terms of the
dimensionless geometry factor
\be
C_{\rm geom}=c_\parallel+\eta^2c_\perp,
\label{eq:ZMbulk-geometry-factor}
\ee
as
\be
W_{\rm bs}\simeq\pi\gamma C_{\rm geom}
 \Gamma_{\rm out}\Gamma_{\rm Th}a^6
 \left[\frac{1}{\Gamma^2}
 -\frac{1}{(\Gamma+\Gamma_\varphi)^2}\right].
\label{eq:ZMbulk-geometry-result}
\ee
The geometry factor $C_{\rm geom}$ depends on the island shape and the
contact position. For a contact at the boundary of a disk,
$\eta=1/\sqrt\pi$ and $C_{\rm geom}=7/(48\pi^2)$; the coefficients and
their derivation are given in Appendix~\ref{app:ZMbulk}.
The transverse relaxation rate is fourth order in the SO coupling,
but the two contact projections give an additional factor
$a^2\eta^2$. The longitudinal rate is sixth order, so both terms
contribute to the sixth-order backscattering law. This agrees with
the closed-path argument following Eq.~\eqref{eq: Wbs-dirty}.
For less symmetric islands, the slow-mode tensor and contact weights
must be calculated for the particular shape.

For negligible bulk loss, $\Gamma_0\ll\Gamma_{\rm out}$, and strong
dephasing, $\Gamma_{\rm out}\ll\Gamma_\varphi\ll\Gamma_{\rm Th}$, the cooperon
is suppressed, and Eq.~\eqref{eq:ZMbulk-total} gives
\aleq{
W_{\rm bs}&\simeq\pi\gamma\left[
\sin^2\theta\frac{\Gamma_\perp}{\Gamma_{\rm out}+\Gamma_\perp}
\right.\\
&\left.\hspace{13mm}+
\cos^2\theta\frac{\Gamma_\parallel}{\Gamma_{\rm out}+\Gamma_\parallel}
\right].
\label{eq:ZMbulk-strong-dephasing}
}
If both rates exceed $\Gamma_{\rm out}$, the probability approaches
$\pi\gamma$, one half of the injection probability. In the opposite
limit, $\Gamma_\perp\ll\Gamma_{\rm out}$, using
Eq.~\eqref{eq:Gamma-in-out}, we obtain
\aleq{
W_{\rm bs}&\simeq\frac{\pi\hbar}{\Delta_{\rm 2D}}
 (a^2\eta^2\Gamma_\perp+\Gamma_\parallel)\\
&\simeq\frac{\pi\hbar\Gamma_{\rm Th}}{\Delta_{\rm 2D}}C_{\rm geom}a^6.
\label{eq:ZMbulk-slow-spin}
}
At fixed geometry, SO splitting and contact parameters,
$D=v_{\rm 2D}^2\tau/2$ and hence $W_{\rm bs}\propto\tau$ in this
regime. Thus, stronger momentum scattering inside the island reduces
backscattering, as in the weak-SO continuum regime, although the latter
has $W_{\rm bs}\propto\tau^2$ [Eq.~\eqref{eq: Wbs-dirty}], at fixed
loss and dephasing rates. The zero-mode expansion is not uniform as
$\Gamma$ approaches the spin-relaxation rates; in that case the
unexpanded denominators in Eq.~\eqref{eq:ZMbulk-total} must be retained
within the accuracy of the slow-mode approximation.

\section{ Conclusion}

Individual spin-flip paths through a diffusive island can connect the
counterpropagating branches of a helical edge. In the coherent limit,
time-reversal symmetry makes the diffuson and cooperon contributions
cancel exactly. Interaction-induced dephasing suppresses the cooperon
and gives a finite backscattering probability, $W_{\rm bs}$.

In the two-dimensional diffusion regime, backscattering can grow
logarithmically with the dephasing rate. In the zero-mode regime,
$W_{\rm bs}$ saturates once dephasing is much faster than escape and
bulk loss. The resulting weak temperature dependence is consistent with
the nearly constant resistance measured for a short edge segment in
HgTe~\cite{Kvon_2023}.

The strength of backscattering depends on where spin rotation takes
place. Weak spin-orbit (SO) coupling at the contact gives a quadratic
dependence on the coupling strength. For uniform Rashba coupling inside
the island and spin-conserving tunneling, the first-order rotation
cancels on return to the same point contact, and the second-order
rotation preserves the out-of-plane spin projection. The leading
spin-flip amplitude is therefore cubic in the coupling, giving a
sixth-power dependence of $W_{\rm bs}$ on the SO splitting,
$$ W_{\rm bs} \propto \Delta _{\rm SO}^6$$
in both
diffusion regimes when spin relaxation is slower than escape and loss.

Our main result is that stronger disorder inside the island can reduce
backscattering along the edge. In the zero-mode regime with weak bulk
SO coupling and slow spin relaxation, $W_{\rm bs}$ is proportional to
the momentum relaxation time:
$$ W_{\rm bs} \propto \tau.$$
 Physically, more frequent momentum scattering
slows spin relaxation, so electrons can lose phase coherence while
retaining much of their spin polarization. The robust edge transport
observed in HgTe with a strongly localized bulk~\cite{Kvon2025} provides
a qualitative experimental parallel.

\section*{Funding}
 The work was carried out with financial support from the Russian Science Foundation (grant No. 25-12-00212), https://rscf.ru/project/25-12-00212/.

\onecolumngrid

\appendix

\section{Fourier transform of the bulk spin-orbit kernel}
\label{app:Fourier}

To evaluate the barred coefficients in Eq.~\eqref{Pepsilon}, we resolve
the angular dependence into harmonics. With $u=r/l$, the angular
average for a harmonic of order $m=0,1,2$ is
\begin{equation}
\int_0^{2\pi}\frac{d\phi}{2\pi}\,
 e^{-iqu\cos(\phi-\phi_q)}e^{\pm im\phi}
 =(-i)^m e^{\pm im\phi_q}J_m(qu).
\end{equation}

The radial integrals reduce to
\begin{equation}
F_m(z;q)=\int_0^\infty du\,e^{-zu}J_m(qu)
 =\frac{1}{\sqrt{z^2+q^2}}
  \left(\frac{q}{z+\sqrt{z^2+q^2}}\right)^m .
\end{equation}
Writing the trigonometric factors in the radial coefficients as
exponentials and suppressing the common argument $q$ of $F_m$, we find
\begin{align}
\bar C_0
 &=\tfrac14\left(2F_0(a)+F_0(z_-)+F_0(z_+)\right),
 \nonumber\\
\bar S_0
 &=\tfrac14\left(2F_0(a)-F_0(z_-)-F_0(z_+)\right),
 \nonumber\\
\bar S_1
 &=\frac{1}{4i}\left(F_1(z_-)-F_1(z_+)\right),
 \nonumber\\
\bar S_2
 &=-\tfrac14\left(2F_2(a)-F_2(z_-)-F_2(z_+)\right),
\label{C0Si}
\end{align}
where $a=1+\epsilon$ and $z_\pm=a\pm2i\alpha$.

\section{Zero-mode calculation for bulk spin-orbit coupling}
\label{app:ZMbulk}

We derive the confined spin-relaxation rates and the spin-flip return
kernel used in Sec.~\ref{sec:ZMbulk}. We start from the stationary
diffusion equations \eqref{eq:ZMbulk-charge} and \eqref{eq:ZMbulk-spin}
with the reflecting boundary condition \eqref{eq:ZMbulk-boundary}.
The calculation uses the small SO parameter $a$ and the hierarchy of
rates specified after Eq.~\eqref{eq:ZMbulk-definitions}.

\subsection{Local spin rotation and confined relaxation rates}

To identify the slow spin modes, we first perform a local spin rotation
\cite{AleinerFalko2001,Burkov2004,Lyubinskiy2006,GalitskiBurkovDasSarma2006},
\be
\mathbf S(\mathbf r)=U(\mathbf r)\widetilde{\mathbf S}(\mathbf r),
\quad
U(\mathbf r)=e^{-K(\mathbf r)},
\quad
K=2\alpha_{\rm SO}(xJ_y-yJ_x),
\label{eq:ZMbulk-gauge}
\ee
Here $q_{\rm so}=2\alpha_{\rm SO}$ is a dimensional inverse length.
Writing $\mathcal D_j=\partial_j+\mathcal A_j$ gives
$\mathcal A_j=\partial_j K$ for the spatially uniform Rashba coupling.
The connection in the rotated frame follows by expanding
$e^K\mathcal D_j e^{-K}$. The two terms in it are
\begin{align}
e^K\mathcal A_j e^{-K}
 &=\mathcal A_j+[K,\mathcal A_j]
   +\tfrac12[K,[K,\mathcal A_j]]+\cdots, \nonumber\\
e^K(\partial_j e^{-K})
 &=-\mathcal A_j-\tfrac12[K,\mathcal A_j]
   -\tfrac16[K,[K,\mathcal A_j]]+\cdots .
\end{align}
Their sum leaves $\tfrac12[K,\mathcal A_j]$ and
$\tfrac13[K,[K,\mathcal A_j]]$ at second and third order,
respectively. Using $[J_i,J_j]=\varepsilon_{ijk}J_k$ gives
\aleq{
\widetilde{\mathcal A}_x&=-\frac{q_{\rm so}^2y}{2}J_z
 -\frac{q_{\rm so}^3y}{3}(xJ_x+yJ_y)+\ldots,\\
\widetilde{\mathcal A}_y&=\frac{q_{\rm so}^2x}{2}J_z
 +\frac{q_{\rm so}^3x}{3}(xJ_x+yJ_y)+\ldots.
\label{eq:ZMbulk-residual}
}
The second-order term annihilates $\mathbf e_z$ and gives the leading
in-plane rates. The third-order term gives the leading out-of-plane
rate in Eq.~\eqref{eq:ZMbulk-confined-rates}.

For example, for a disk of radius $R=L/\sqrt\pi$, one has
\be
c_\perp=\frac{1}{8\pi},\qquad
c_\parallel=\frac{1}{48\pi^2}.
\label{eq:ZMbulk-disk-rates}
\ee
For a unit polarization $\mathbf s$ in the rotated frame, write the
spin profile as $\mathbf s+\delta\mathbf S$, where $\delta\mathbf S$
has zero area average. To leading order in the connection that acts
on $\mathbf s$, the covariant diffusion quadratic form is
\begin{equation}
\frac{D}{A}\int\limits_A d^2\mathbf r
 \sum_{j=x,y}\left|\partial_j\delta\mathbf S+
                    \widetilde{\mathcal A}_j\mathbf s\right|^2 .
\end{equation}
The reflecting boundary condition allows the fast component
$\delta\mathbf S$ to remove the longitudinal spatial gradient part
of each spin component of the connection. In particular, for a
spatial vector $\mathbf b$ with zero normal component, minimizing
$\int_A d^2\mathbf r\,|\mathbf b-\nabla\chi|^2$ gives
$\nabla^2\chi=\nabla\cdot\mathbf b$ with $\partial_{\mathbf n}\chi=0$.

For the disk, the spatial vector $(-y,x)$ is tangential at the wall
and divergence-free. For a uniform in-plane spin, the second-order
connection therefore needs no gradient subtraction. Its mean square
gives the transverse relaxation rate
\begin{equation}
\Gamma_\perp=D\frac{q_{\rm so}^4}{4}\langle r^2\rangle_A
            =\frac{Dq_{\rm so}^4R^2}{8},
\qquad
\langle f\rangle_A=\frac{1}{A}\int_A d^2\mathbf r\,f(\mathbf r).
\end{equation}
Here $\langle\cdot\rangle_A$ denotes the area average.

For an out-of-plane spin, the third-order connection acting on
$\mathbf e_z$ has two in-plane spin components with spatial vectors
\begin{equation}
\mathbf b_x=y(-y,x),\qquad \mathbf b_y=-x(-y,x)
\end{equation}
after extracting the common factor $q_{\rm so}^3/3$. These vectors are
tangential at the wall, with divergences $x$ and $y$, respectively.
Eliminating the fast modes subtracts the gradients of the solutions
to the corresponding Neumann problems,
\begin{align}
\nabla^2\chi_x&=x,&
\chi_x&=x(r^2-3R^2)/8,\nonumber\\
\nabla^2\chi_y&=y,&
\chi_y&=y(r^2-3R^2)/8,\qquad
\left.\partial_r\chi_{x,y}\right|_{r=R}=0 .
\end{align}
The remaining vectors are divergence-free and orthogonal to the
subtracted gradients in the area average. Integrating by parts gives
\begin{align}
\langle|\nabla\chi_x|^2+|\nabla\chi_y|^2\rangle_A
 &=-\langle x\chi_x+y\chi_y\rangle_A \nonumber\\
 &=\frac{3R^2\langle r^2\rangle_A-\langle r^4\rangle_A}{8}
 =\frac{7R^4}{48}.
\end{align}
The boundary term vanishes by the Neumann condition. Since
$|\mathbf b_x|^2+|\mathbf b_y|^2=r^4$ and
$\langle r^4\rangle_A=R^4/3$, the out-of-plane relaxation rate is
\begin{align}
\Gamma_\parallel
 &=\frac{Dq_{\rm so}^6}{9}
   \big\langle|\mathbf b_x-\nabla\chi_x|^2+
              |\mathbf b_y-\nabla\chi_y|^2\big\rangle_A \nonumber\\
 &=\frac{Dq_{\rm so}^6}{9}\left(\frac{R^4}{3}-\frac{7R^4}{48}\right)
 =\frac{Dq_{\rm so}^6R^4}{48}.
\end{align}
These rates give the dimensionless coefficients in
Eq.~\eqref{eq:ZMbulk-disk-rates} upon using $a=q_{\rm so}L$ and
$R=L/\sqrt\pi$ \cite{Lyubinskiy2006,SlipkoPershin2011}.

\subsection{Projection onto the slow modes}

Importantly, the rotation \eqref{eq:ZMbulk-gauge} must also be applied
to the tunneling source and to the spin projection at the contact.
Let $r_0=|\mathbf r_0|$ and $\eta=r_0/L$. With the $x$ axis
along $\mathbf r_0$, the injected polarization in the transformed basis is
\be
\mathbf u=U^{-1}(\mathbf r_0)\mathbf e_z
=(\sin\theta,0,\cos\theta)^T,\qquad \theta=a\eta.
\label{eq:ZMbulk-contact-vector}
\ee
We project Eqs.~\eqref{eq:ZMbulk-charge} and \eqref{eq:ZMbulk-spin}
onto the slow modes and average over the island area. The point source
integrates to unity. Evaluating the contact sink with the leading
mode profiles adds the escape rate $\Gamma_{\rm out}$ to the bulk
loss rate $\Gamma_0$ in both channels. The projected equations are
\aleq{
\Gamma\bar n&=J_{\rm in}/A,\\
(\Gamma+\hat\Gamma_{\rm s}^{(0)})
\overline{\widetilde{\mathbf S}}&=(J_{\rm in}/A)\mathbf u.
\label{eq:ZMbulk-effective-equations}
}
The physical spin at the exit is projected onto the same vector,
$S_z(\mathbf r_0)\simeq\mathbf u^T
\overline{\widetilde{\mathbf S}}$. Hence,
\aleq{
\bar n&=\frac{J_{\rm in}}{A\Gamma},\\
S_z(\mathbf r_0)&\simeq\frac{J_{\rm in}}{A}
\left[\frac{\sin^2\theta}{\Gamma+\Gamma_\perp}
+\frac{\cos^2\theta}{\Gamma+\Gamma_\parallel}\right].
\label{eq:ZMbulk-contact-projection}
}
In the same approximation, $n(\mathbf r_0)\simeq\bar n$.
The backward flux in the diffuson channel is
\begin{equation}
J_{\rm bs}^{\rm D}
 =\frac{A\Gamma_{\rm out}}{2}
  [n(\mathbf r_0)-S_z(\mathbf r_0)] .
\end{equation}
Substituting Eq.~\eqref{eq:ZMbulk-contact-projection} and dividing
by the incident edge flux $J_{\rm edge}$, with
$J_{\rm in}=2\pi\gamma J_{\rm edge}$, gives
Eq.~\eqref{eq:ZMbulk-classical}. The cooperon uses the same projected
kernel with $\Gamma$ shifted by $\Gamma_\varphi$ and with the
opposite sign, giving Eq.~\eqref{eq:ZMbulk-total}.

\subsection{Weak relaxation and strong dephasing}

To expand the two terms of Eq.~\eqref{eq:ZMbulk-total}, we write
$F_0(\Gamma)$ as a weighted difference of scalar resolvents,
\begin{equation}
F_0(\Gamma)=\sin^2\theta\,\frac{\Gamma_\perp}{\Gamma(\Gamma+\Gamma_\perp)}
       +\cos^2\theta\,\frac{\Gamma_\parallel}{\Gamma(\Gamma+\Gamma_\parallel)}.
\end{equation}
In the weak-relaxation regime of Sec.~\ref{sec:ZMbulk}, the
spin-relaxation rates are small compared with both arguments of
$F_0$. Expanding the denominators and using
$\sin^2\theta=a^2\eta^2+O(a^4)$ gives
\aleq{
W_{\rm bs}&\simeq\pi\gamma\Gamma_{\rm out}
 (a^2\eta^2\Gamma_\perp+\Gamma_\parallel)\\
&\quad\times\left[\frac{1}{\Gamma^2}
 -\frac{1}{(\Gamma+\Gamma_\varphi)^2}\right].
\label{eq:ZMbulk-weak-SO}
}
Substituting the rates from Eq.~\eqref{eq:ZMbulk-confined-rates}
then gives Eq.~\eqref{eq:ZMbulk-geometry-result}. This expansion
retains the leading inverse-square term of each kernel within the
weak-relaxation hierarchy.

For $\Gamma_0\ll\Gamma_{\rm out}\ll\Gamma_\varphi\ll\Gamma_{\rm Th}$,
dropping the cooperon and setting $\Gamma\simeq\Gamma_{\rm out}$
in the diffuson yields Eq.~\eqref{eq:ZMbulk-strong-dephasing}. If
$\Gamma_\perp\ll\Gamma_{\rm out}$ as well, both denominators in that
equation may be replaced by $\Gamma_{\rm out}$ to leading order.
Using $\gamma/\Gamma_{\rm out}=\hbar/\Delta_{\rm 2D}$ then gives
Eq.~\eqref{eq:ZMbulk-slow-spin}.

\twocolumngrid


\begin{thebibliography}{29}\makeatletter
\providecommand \@ifxundefined [1]{\@ifx{#1\undefined}
}\providecommand \@ifnum [1]{\ifnum #1\expandafter \@firstoftwo
 \else \expandafter \@secondoftwo
 \fi
}\providecommand \@ifx [1]{\ifx #1\expandafter \@firstoftwo
 \else \expandafter \@secondoftwo
 \fi
}\providecommand \natexlab [1]{#1}\providecommand \enquote  [1]{``#1''}\providecommand \bibnamefont  [1]{#1}\providecommand \bibfnamefont [1]{#1}\providecommand \citenamefont [1]{#1}\providecommand \href@noop [0]{\@secondoftwo}\providecommand \href [0]{\begingroup \@sanitize@url \@href}\providecommand \@href[1]{\@@startlink{#1}\@@href}\providecommand \@@href[1]{\endgroup#1\@@endlink}\providecommand \@sanitize@url [0]{\catcode `\\12\catcode `\$12\catcode
  `\&12\catcode `\#12\catcode `\^12\catcode `\_12\catcode `\%12\relax}\providecommand \@@startlink[1]{}\providecommand \@@endlink[0]{}\providecommand \url  [0]{\begingroup\@sanitize@url \@url }\providecommand \@url [1]{\endgroup\@href {#1}{\urlprefix }}\providecommand \urlprefix  [0]{URL }\providecommand \Eprint [0]{\href }\providecommand \doibase [0]{https://doi.org/}\providecommand \selectlanguage [0]{\@gobble}\providecommand \bibinfo  [0]{\@secondoftwo}\providecommand \bibfield  [0]{\@secondoftwo}\providecommand \translation [1]{[#1]}\providecommand \BibitemOpen [0]{}\providecommand \bibitemStop [0]{}\providecommand \bibitemNoStop [0]{.\EOS\space}\providecommand \EOS [0]{\spacefactor3000\relax}\providecommand \BibitemShut  [1]{\csname bibitem#1\endcsname}\let\auto@bib@innerbib\@empty
\bibitem [{\citenamefont {Bernevig}\ and\ \citenamefont
  {Zhang}(2006)}]{Bernevig_2006_1}\BibitemOpen
  \bibfield  {author} {\bibinfo {author} {\bibfnamefont {B.~A.}\ \bibnamefont
  {Bernevig}}\ and\ \bibinfo {author} {\bibfnamefont {S.-C.}\ \bibnamefont
  {Zhang}},\ }\href {https://doi.org/10.1103/physrevlett.96.106802} {\bibfield
  {journal} {\bibinfo  {journal} {Physical Review Letters}\ }\textbf {\bibinfo
  {volume} {96}},\ \bibinfo {pages} {106802} (\bibinfo {year}
  {2006})}\BibitemShut {NoStop}\bibitem [{\citenamefont {Bernevig}\ \emph {et~al.}(2006)\citenamefont
  {Bernevig}, \citenamefont {Hughes},\ and\ \citenamefont
  {Zhang}}]{Bernevig_2006_2}\BibitemOpen
  \bibfield  {author} {\bibinfo {author} {\bibfnamefont {B.~A.}\ \bibnamefont
  {Bernevig}}, \bibinfo {author} {\bibfnamefont {T.~L.}\ \bibnamefont
  {Hughes}},\ and\ \bibinfo {author} {\bibfnamefont {S.-C.}\ \bibnamefont
  {Zhang}},\ }\href {https://doi.org/10.1126/science.1133734} {\bibfield
  {journal} {\bibinfo  {journal} {Science}\ }\textbf {\bibinfo {volume}
  {314}},\ \bibinfo {pages} {1757--1761} (\bibinfo {year} {2006})}\BibitemShut
  {NoStop}\bibitem [{\citenamefont {Kane}\ and\ \citenamefont {Mele}(2005)}]{Kane_2005}\BibitemOpen
  \bibfield  {author} {\bibinfo {author} {\bibfnamefont {C.~L.}\ \bibnamefont
  {Kane}}\ and\ \bibinfo {author} {\bibfnamefont {E.~J.}\ \bibnamefont
  {Mele}},\ }\href {https://doi.org/10.1103/physrevlett.95.146802} {\bibfield
  {journal} {\bibinfo  {journal} {Physical Review Letters}\ }\textbf {\bibinfo
  {volume} {95}},\ \bibinfo {pages} {146802} (\bibinfo {year}
  {2005})}\BibitemShut {NoStop}\bibitem [{\citenamefont {König}\ \emph {et~al.}(2007)\citenamefont {König},
  \citenamefont {Wiedmann}, \citenamefont {Brüne}, \citenamefont {Roth},
  \citenamefont {Buhmann}, \citenamefont {Molenkamp}, \citenamefont {Qi},\ and\
  \citenamefont {Zhang}}]{Molenkamp_2007}\BibitemOpen
  \bibfield  {author} {\bibinfo {author} {\bibfnamefont {M.}~\bibnamefont
  {König}}, \bibinfo {author} {\bibfnamefont {S.}~\bibnamefont {Wiedmann}},
  \bibinfo {author} {\bibfnamefont {C.}~\bibnamefont {Brüne}}, \bibinfo
  {author} {\bibfnamefont {A.}~\bibnamefont {Roth}}, \bibinfo {author}
  {\bibfnamefont {H.}~\bibnamefont {Buhmann}}, \bibinfo {author} {\bibfnamefont
  {L.~W.}\ \bibnamefont {Molenkamp}}, \bibinfo {author} {\bibfnamefont {X.-L.}\
  \bibnamefont {Qi}},\ and\ \bibinfo {author} {\bibfnamefont {S.-C.}\
  \bibnamefont {Zhang}},\ }\href {https://doi.org/10.1126/science.1148047}
  {\bibfield  {journal} {\bibinfo  {journal} {Science}\ }\textbf {\bibinfo
  {volume} {318}},\ \bibinfo {pages} {766--770} (\bibinfo {year}
  {2007})}\BibitemShut {NoStop}\bibitem [{\citenamefont {K\"onig}\ \emph {et~al.}(2013)\citenamefont
  {K\"onig}, \citenamefont {Baenninger}, \citenamefont {Garcia}, \citenamefont
  {Harjee}, \citenamefont {Pruitt}, \citenamefont {Ames}, \citenamefont
  {Leubner}, \citenamefont {Br\"une}, \citenamefont {Buhmann}, \citenamefont
  {Molenkamp},\ and\ \citenamefont {Goldhaber-Gordon}}]{Molenkamp_2013}\BibitemOpen
  \bibfield  {author} {\bibinfo {author} {\bibfnamefont {M.}~\bibnamefont
  {K\"onig}}, \bibinfo {author} {\bibfnamefont {M.}~\bibnamefont {Baenninger}},
  \bibinfo {author} {\bibfnamefont {A.~G.~F.}\ \bibnamefont {Garcia}}, \bibinfo
  {author} {\bibfnamefont {N.}~\bibnamefont {Harjee}}, \bibinfo {author}
  {\bibfnamefont {B.~L.}\ \bibnamefont {Pruitt}}, \bibinfo {author}
  {\bibfnamefont {C.}~\bibnamefont {Ames}}, \bibinfo {author} {\bibfnamefont
  {P.}~\bibnamefont {Leubner}}, \bibinfo {author} {\bibfnamefont
  {C.}~\bibnamefont {Br\"une}}, \bibinfo {author} {\bibfnamefont
  {H.}~\bibnamefont {Buhmann}}, \bibinfo {author} {\bibfnamefont {L.~W.}\
  \bibnamefont {Molenkamp}},\ and\ \bibinfo {author} {\bibfnamefont
  {D.}~\bibnamefont {Goldhaber-Gordon}},\ }\href
  {https://doi.org/10.1103/physrevx.3.021003} {\bibfield  {journal} {\bibinfo
  {journal} {Physical Review X}\ }\textbf {\bibinfo {volume} {3}},\ \bibinfo
  {pages} {021003} (\bibinfo {year} {2013})}\BibitemShut {NoStop}\bibitem [{\citenamefont {Gusev}\ \emph {et~al.}(2019)\citenamefont {Gusev},
  \citenamefont {Kvon}, \citenamefont {Olshanetsky},\ and\ \citenamefont
  {Mikhailov}}]{Kvon_2019}\BibitemOpen
  \bibfield  {author} {\bibinfo {author} {\bibfnamefont {G.}~\bibnamefont
  {Gusev}}, \bibinfo {author} {\bibfnamefont {Z.}~\bibnamefont {Kvon}},
  \bibinfo {author} {\bibfnamefont {E.}~\bibnamefont {Olshanetsky}},\ and\
  \bibinfo {author} {\bibfnamefont {N.}~\bibnamefont {Mikhailov}},\ }\href
  {https://doi.org/10.1016/j.ssc.2019.113701} {\bibfield  {journal} {\bibinfo
  {journal} {Solid State Communications}\ }\textbf {\bibinfo {volume} {302}},\
  \bibinfo {pages} {113701} (\bibinfo {year} {2019})}\BibitemShut {NoStop}\bibitem [{\citenamefont {Olshanetsky}\ \emph {et~al.}(2023)\citenamefont
  {Olshanetsky}, \citenamefont {Kvon}, \citenamefont {Gusev},\ and\
  \citenamefont {Mikhailov}}]{Kvon_2023}\BibitemOpen
  \bibfield  {author} {\bibinfo {author} {\bibfnamefont {E.}~\bibnamefont
  {Olshanetsky}}, \bibinfo {author} {\bibfnamefont {Z.}~\bibnamefont {Kvon}},
  \bibinfo {author} {\bibfnamefont {G.}~\bibnamefont {Gusev}},\ and\ \bibinfo
  {author} {\bibfnamefont {N.}~\bibnamefont {Mikhailov}},\ }\href
  {https://doi.org/10.1016/j.physe.2022.115605} {\bibfield  {journal} {\bibinfo
   {journal} {Physica E: Low-dimensional Systems and Nanostructures}\ }\textbf
  {\bibinfo {volume} {147}},\ \bibinfo {pages} {115605} (\bibinfo {year}
  {2023})}\BibitemShut {NoStop}\bibitem [{\citenamefont {Schmidt}\ \emph {et~al.}(2012)\citenamefont
  {Schmidt}, \citenamefont {Rachel}, \citenamefont {von Oppen},\ and\
  \citenamefont {Glazman}}]{Glazman_2012}\BibitemOpen
  \bibfield  {author} {\bibinfo {author} {\bibfnamefont {T.~L.}\ \bibnamefont
  {Schmidt}}, \bibinfo {author} {\bibfnamefont {S.}~\bibnamefont {Rachel}},
  \bibinfo {author} {\bibfnamefont {F.}~\bibnamefont {von Oppen}},\ and\
  \bibinfo {author} {\bibfnamefont {L.~I.}\ \bibnamefont {Glazman}},\ }\href
  {https://doi.org/10.1103/physrevlett.108.156402} {\bibfield  {journal}
  {\bibinfo  {journal} {Physical Review Letters}\ }\textbf {\bibinfo {volume}
  {108}},\ \bibinfo {pages} {156402} (\bibinfo {year} {2012})}\BibitemShut
  {NoStop}\bibitem [{\citenamefont {V\"ayrynen}\ \emph {et~al.}(2013)\citenamefont
  {V\"ayrynen}, \citenamefont {Goldstein},\ and\ \citenamefont
  {Glazman}}]{Glazman_2013_2}\BibitemOpen
  \bibfield  {author} {\bibinfo {author} {\bibfnamefont {J.~I.}\ \bibnamefont
  {V\"ayrynen}}, \bibinfo {author} {\bibfnamefont {M.}~\bibnamefont
  {Goldstein}},\ and\ \bibinfo {author} {\bibfnamefont {L.~I.}\ \bibnamefont
  {Glazman}},\ }\href {https://doi.org/10.1103/physrevlett.110.216402}
  {\bibfield  {journal} {\bibinfo  {journal} {Physical Review Letters}\
  }\textbf {\bibinfo {volume} {110}},\ \bibinfo {pages} {216402} (\bibinfo
  {year} {2013})}\BibitemShut {NoStop}\bibitem [{\citenamefont {V\"ayrynen}\ \emph {et~al.}(2014)\citenamefont
  {V\"ayrynen}, \citenamefont {Goldstein}, \citenamefont {Gefen},\ and\
  \citenamefont {Glazman}}]{Glazman_2014}\BibitemOpen
  \bibfield  {author} {\bibinfo {author} {\bibfnamefont {J.~I.}\ \bibnamefont
  {V\"ayrynen}}, \bibinfo {author} {\bibfnamefont {M.}~\bibnamefont
  {Goldstein}}, \bibinfo {author} {\bibfnamefont {Y.}~\bibnamefont {Gefen}},\
  and\ \bibinfo {author} {\bibfnamefont {L.~I.}\ \bibnamefont {Glazman}},\
  }\href {https://doi.org/10.1103/physrevb.90.115309} {\bibfield  {journal}
  {\bibinfo  {journal} {Physical Review B}\ }\textbf {\bibinfo {volume} {90}},\
  \bibinfo {pages} {115309} (\bibinfo {year} {2014})}\BibitemShut {NoStop}\bibitem [{\citenamefont {Sablikov}(2020)}]{Sablikov_2020}\BibitemOpen
  \bibfield  {author} {\bibinfo {author} {\bibfnamefont {V.~A.}\ \bibnamefont
  {Sablikov}},\ }\href {https://doi.org/10.1103/physrevb.102.075434} {\bibfield
   {journal} {\bibinfo  {journal} {Physical Review B}\ }\textbf {\bibinfo
  {volume} {102}},\ \bibinfo {pages} {075434} (\bibinfo {year}
  {2020})}\BibitemShut {NoStop}\bibitem [{\citenamefont {Altshuler}\ \emph {et~al.}(1982)\citenamefont
  {Altshuler}, \citenamefont {Aronov},\ and\ \citenamefont
  {Khmelnitsky}}]{Altshuler1982}\BibitemOpen
  \bibfield  {author} {\bibinfo {author} {\bibfnamefont {B.~L.}\ \bibnamefont
  {Altshuler}}, \bibinfo {author} {\bibfnamefont {A.~G.}\ \bibnamefont
  {Aronov}},\ and\ \bibinfo {author} {\bibfnamefont {D.~E.}\ \bibnamefont
  {Khmelnitsky}},\ }\href {https://doi.org/10.1088/0022-3719/15/36/018}
  {\bibfield  {journal} {\bibinfo  {journal} {Journal of Physics C: Solid State
  Physics}\ }\textbf {\bibinfo {volume} {15}},\ \bibinfo {pages} {7367--7386}
  (\bibinfo {year} {1982})}\BibitemShut {NoStop}\bibitem [{\citenamefont {Narozhny}\ \emph {et~al.}(2002)\citenamefont
  {Narozhny}, \citenamefont {Zala},\ and\ \citenamefont
  {Aleiner}}]{Narozhny2002}\BibitemOpen
  \bibfield  {author} {\bibinfo {author} {\bibfnamefont {B.~N.}\ \bibnamefont
  {Narozhny}}, \bibinfo {author} {\bibfnamefont {G.}~\bibnamefont {Zala}},\
  and\ \bibinfo {author} {\bibfnamefont {I.~L.}\ \bibnamefont {Aleiner}},\
  }\href {https://doi.org/10.1103/physrevb.65.180202} {\bibfield  {journal}
  {\bibinfo  {journal} {Physical Review B}\ }\textbf {\bibinfo {volume} {65}},\
  \bibinfo {pages} {180202} (\bibinfo {year} {2002})}\BibitemShut {NoStop}\bibitem [{\citenamefont {Dmitriev}\ \emph {et~al.}(2010)\citenamefont
  {Dmitriev}, \citenamefont {Gornyi}, \citenamefont {Kachorovskii},\ and\
  \citenamefont {Polyakov}}]{Dmitriev_2010}\BibitemOpen
  \bibfield  {author} {\bibinfo {author} {\bibfnamefont {A.~P.}\ \bibnamefont
  {Dmitriev}}, \bibinfo {author} {\bibfnamefont {I.~V.}\ \bibnamefont
  {Gornyi}}, \bibinfo {author} {\bibfnamefont {V.~Y.}\ \bibnamefont
  {Kachorovskii}},\ and\ \bibinfo {author} {\bibfnamefont {D.~G.}\ \bibnamefont
  {Polyakov}},\ }\href {https://doi.org/10.1103/physrevlett.105.036402}
  {\bibfield  {journal} {\bibinfo  {journal} {Physical Review Letters}\
  }\textbf {\bibinfo {volume} {105}},\ \bibinfo {pages} {036402} (\bibinfo
  {year} {2010})}\BibitemShut {NoStop}\bibitem [{\citenamefont {Krainov}\ \emph {et~al.}(2025)\citenamefont
  {Krainov}, \citenamefont {Niyazov}, \citenamefont {Aristov},\ and\
  \citenamefont {Kachorovskii}}]{Krainov_2025}\BibitemOpen
  \bibfield  {author} {\bibinfo {author} {\bibfnamefont {I.~V.}\ \bibnamefont
  {Krainov}}, \bibinfo {author} {\bibfnamefont {R.~A.}\ \bibnamefont
  {Niyazov}}, \bibinfo {author} {\bibfnamefont {D.~N.}\ \bibnamefont
  {Aristov}},\ and\ \bibinfo {author} {\bibfnamefont {V.~Y.}\ \bibnamefont
  {Kachorovskii}},\ }\href {https://doi.org/10.1134/s0021364024603907}
  {\bibfield  {journal} {\bibinfo  {journal} {JETP Letters}\ }\textbf {\bibinfo
  {volume} {122}},\ \bibinfo {pages} {517--527} (\bibinfo {year}
  {2025})}\BibitemShut {NoStop}\bibitem [{\citenamefont {Krainov}\ \emph {et~al.}()\citenamefont {Krainov},
  \citenamefont {Niyazov}, \citenamefont {Aristov},\ and\ \citenamefont
  {Kachorovskii}}]{Krainov_2026}\BibitemOpen
  \bibfield  {author} {\bibinfo {author} {\bibfnamefont {I.~V.}\ \bibnamefont
  {Krainov}}, \bibinfo {author} {\bibfnamefont {R.~A.}\ \bibnamefont
  {Niyazov}}, \bibinfo {author} {\bibfnamefont {D.~N.}\ \bibnamefont
  {Aristov}},\ and\ \bibinfo {author} {\bibfnamefont {V.~Y.}\ \bibnamefont
  {Kachorovskii}},\ }\bibinfo {note} {in preparation}\BibitemShut {NoStop}\bibitem [{\citenamefont {Blanter}(1996)}]{Blanter1996}\BibitemOpen
  \bibfield  {author} {\bibinfo {author} {\bibfnamefont {Y.~M.}\ \bibnamefont
  {Blanter}},\ }\href {https://doi.org/10.1103/physrevb.54.12807} {\bibfield
  {journal} {\bibinfo  {journal} {Physical Review B}\ }\textbf {\bibinfo
  {volume} {54}},\ \bibinfo {pages} {12807--12819} (\bibinfo {year}
  {1996})}\BibitemShut {NoStop}\bibitem [{\citenamefont {Treiber}\ \emph {et~al.}(2011)\citenamefont
  {Treiber}, \citenamefont {Texier}, \citenamefont {Yevtushenko}, \citenamefont
  {von Delft},\ and\ \citenamefont {Lerner}}]{Treiber2011}\BibitemOpen
  \bibfield  {author} {\bibinfo {author} {\bibfnamefont {M.}~\bibnamefont
  {Treiber}}, \bibinfo {author} {\bibfnamefont {C.}~\bibnamefont {Texier}},
  \bibinfo {author} {\bibfnamefont {O.~M.}\ \bibnamefont {Yevtushenko}},
  \bibinfo {author} {\bibfnamefont {J.}~\bibnamefont {von Delft}},\ and\
  \bibinfo {author} {\bibfnamefont {I.~V.}\ \bibnamefont {Lerner}},\ }\href
  {https://doi.org/10.1103/physrevb.84.054204} {\bibfield  {journal} {\bibinfo
  {journal} {Physical Review B}\ }\textbf {\bibinfo {volume} {84}},\ \bibinfo
  {pages} {054204} (\bibinfo {year} {2011})}\BibitemShut {NoStop}\bibitem [{\citenamefont {Kozii}\ and\ \citenamefont
  {Skvortsov}(2016)}]{Kozii2016}\BibitemOpen
  \bibfield  {author} {\bibinfo {author} {\bibfnamefont {V.~A.}\ \bibnamefont
  {Kozii}}\ and\ \bibinfo {author} {\bibfnamefont {M.~A.}\ \bibnamefont
  {Skvortsov}},\ }\href {https://doi.org/10.1016/j.aop.2016.04.005} {\bibfield
  {journal} {\bibinfo  {journal} {Annals of Physics}\ }\textbf {\bibinfo
  {volume} {371}},\ \bibinfo {pages} {20--52} (\bibinfo {year}
  {2016})}\BibitemShut {NoStop}\bibitem [{\citenamefont {Essert}\ \emph {et~al.}(2015)\citenamefont {Essert},
  \citenamefont {Krueckl},\ and\ \citenamefont {Richter}}]{Essert2015}\BibitemOpen
  \bibfield  {author} {\bibinfo {author} {\bibfnamefont {S.}~\bibnamefont
  {Essert}}, \bibinfo {author} {\bibfnamefont {V.}~\bibnamefont {Krueckl}},\
  and\ \bibinfo {author} {\bibfnamefont {K.}~\bibnamefont {Richter}},\ }\href
  {https://doi.org/10.1103/physrevb.92.205306} {\bibfield  {journal} {\bibinfo
  {journal} {Physical Review B}\ }\textbf {\bibinfo {volume} {92}},\ \bibinfo
  {pages} {205306} (\bibinfo {year} {2015})}\BibitemShut {NoStop}\bibitem [{\citenamefont {Khudaiberdiev}\ \emph {et~al.}(2025)\citenamefont
  {Khudaiberdiev}, \citenamefont {Kvon}, \citenamefont {Ryzhkov}, \citenamefont
  {Kozlov}, \citenamefont {Mikhailov},\ and\ \citenamefont
  {Pimenov}}]{Kvon2025}\BibitemOpen
  \bibfield  {author} {\bibinfo {author} {\bibfnamefont {D.~A.}\ \bibnamefont
  {Khudaiberdiev}}, \bibinfo {author} {\bibfnamefont {Z.~D.}\ \bibnamefont
  {Kvon}}, \bibinfo {author} {\bibfnamefont {M.~S.}\ \bibnamefont {Ryzhkov}},
  \bibinfo {author} {\bibfnamefont {D.~A.}\ \bibnamefont {Kozlov}}, \bibinfo
  {author} {\bibfnamefont {N.~N.}\ \bibnamefont {Mikhailov}},\ and\ \bibinfo
  {author} {\bibfnamefont {A.}~\bibnamefont {Pimenov}},\ }\href
  {https://doi.org/10.1103/physrevresearch.7.l022033} {\bibfield  {journal}
  {\bibinfo  {journal} {Physical Review Research}\ }\textbf {\bibinfo {volume}
  {7}},\ \bibinfo {pages} {L022033} (\bibinfo {year} {2025})}\BibitemShut
  {NoStop}\bibitem [{\citenamefont {Dmitriev}\ \emph {et~al.}(1997)\citenamefont
  {Dmitriev}, \citenamefont {Kachorovskii},\ and\ \citenamefont
  {Gornyi}}]{Dmitriev1997}\BibitemOpen
  \bibfield  {author} {\bibinfo {author} {\bibfnamefont {A.}~\bibnamefont
  {Dmitriev}}, \bibinfo {author} {\bibfnamefont {V.~Y.}\ \bibnamefont
  {Kachorovskii}},\ and\ \bibinfo {author} {\bibfnamefont {I.}~\bibnamefont
  {Gornyi}},\ }\href {https://doi.org/10.1103/physrevb.56.9910} {\bibfield
  {journal} {\bibinfo  {journal} {Physical Review B}\ }\textbf {\bibinfo
  {volume} {56}},\ \bibinfo {pages} {9910--9917} (\bibinfo {year}
  {1997})}\BibitemShut {NoStop}\bibitem [{\citenamefont {Hikami}\ \emph {et~al.}(1980)\citenamefont {Hikami},
  \citenamefont {Larkin},\ and\ \citenamefont {Nagaoka}}]{Hikami1980}\BibitemOpen
  \bibfield  {author} {\bibinfo {author} {\bibfnamefont {S.}~\bibnamefont
  {Hikami}}, \bibinfo {author} {\bibfnamefont {A.~I.}\ \bibnamefont {Larkin}},\
  and\ \bibinfo {author} {\bibfnamefont {Y.}~\bibnamefont {Nagaoka}},\ }\href
  {https://doi.org/10.1143/ptp.63.707} {\bibfield  {journal} {\bibinfo
  {journal} {Progress of Theoretical Physics}\ }\textbf {\bibinfo {volume}
  {63}},\ \bibinfo {pages} {707--710} (\bibinfo {year} {1980})}\BibitemShut
  {NoStop}\bibitem [{\citenamefont {Golub}(2005)}]{Golub2005}\BibitemOpen
  \bibfield  {author} {\bibinfo {author} {\bibfnamefont {L.~E.}\ \bibnamefont
  {Golub}},\ }\href {https://doi.org/10.1103/physrevb.71.235310} {\bibfield
  {journal} {\bibinfo  {journal} {Physical Review B}\ }\textbf {\bibinfo
  {volume} {71}},\ \bibinfo {pages} {235310} (\bibinfo {year}
  {2005})}\BibitemShut {NoStop}\bibitem [{\citenamefont {Aleiner}\ and\ \citenamefont
  {Fal'ko}(2001)}]{AleinerFalko2001}\BibitemOpen
  \bibfield  {author} {\bibinfo {author} {\bibfnamefont {I.~L.}\ \bibnamefont
  {Aleiner}}\ and\ \bibinfo {author} {\bibfnamefont {V.~I.}\ \bibnamefont
  {Fal'ko}},\ }\href {https://doi.org/10.1103/physrevlett.87.256801} {\bibfield
   {journal} {\bibinfo  {journal} {Physical Review Letters}\ }\textbf {\bibinfo
  {volume} {87}},\ \bibinfo {pages} {256801} (\bibinfo {year}
  {2001})}\BibitemShut {NoStop}\bibitem [{\citenamefont {Burkov}\ \emph {et~al.}(2004)\citenamefont {Burkov},
  \citenamefont {Núñez},\ and\ \citenamefont {MacDonald}}]{Burkov2004}\BibitemOpen
  \bibfield  {author} {\bibinfo {author} {\bibfnamefont {A.~A.}\ \bibnamefont
  {Burkov}}, \bibinfo {author} {\bibfnamefont {A.~S.}\ \bibnamefont
  {Núñez}},\ and\ \bibinfo {author} {\bibfnamefont {A.~H.}\ \bibnamefont
  {MacDonald}},\ }\href {https://doi.org/10.1103/physrevb.70.155308} {\bibfield
   {journal} {\bibinfo  {journal} {Physical Review B}\ }\textbf {\bibinfo
  {volume} {70}},\ \bibinfo {pages} {155308} (\bibinfo {year}
  {2004})}\BibitemShut {NoStop}\bibitem [{\citenamefont {Lyubinskiy}(2006)}]{Lyubinskiy2006}\BibitemOpen
  \bibfield  {author} {\bibinfo {author} {\bibfnamefont {I.~S.}\ \bibnamefont
  {Lyubinskiy}},\ }\href {https://doi.org/10.1134/s002136400608008x} {\bibfield
   {journal} {\bibinfo  {journal} {JETP Letters}\ }\textbf {\bibinfo {volume}
  {83}},\ \bibinfo {pages} {336--339} (\bibinfo {year} {2006})}\BibitemShut
  {NoStop}\bibitem [{\citenamefont {Galitski}\ \emph {et~al.}(2006)\citenamefont
  {Galitski}, \citenamefont {Burkov},\ and\ \citenamefont
  {Das~Sarma}}]{GalitskiBurkovDasSarma2006}\BibitemOpen
  \bibfield  {author} {\bibinfo {author} {\bibfnamefont {V.~M.}\ \bibnamefont
  {Galitski}}, \bibinfo {author} {\bibfnamefont {A.~A.}\ \bibnamefont
  {Burkov}},\ and\ \bibinfo {author} {\bibfnamefont {S.}~\bibnamefont
  {Das~Sarma}},\ }\href {https://doi.org/10.1103/physrevb.74.115331} {\bibfield
   {journal} {\bibinfo  {journal} {Physical Review B}\ }\textbf {\bibinfo
  {volume} {74}},\ \bibinfo {pages} {115331} (\bibinfo {year}
  {2006})}\BibitemShut {NoStop}\bibitem [{\citenamefont {Slipko}\ and\ \citenamefont
  {Pershin}(2011)}]{SlipkoPershin2011}\BibitemOpen
  \bibfield  {author} {\bibinfo {author} {\bibfnamefont {V.~A.}\ \bibnamefont
  {Slipko}}\ and\ \bibinfo {author} {\bibfnamefont {Y.~V.}\ \bibnamefont
  {Pershin}},\ }\href {https://doi.org/10.1103/physrevb.84.075331} {\bibfield
  {journal} {\bibinfo  {journal} {Physical Review B}\ }\textbf {\bibinfo
  {volume} {84}},\ \bibinfo {pages} {075331} (\bibinfo {year}
  {2011})}\BibitemShut {NoStop}\end{thebibliography}
\end{document}